\pdfoutput=1
\documentclass[11pt]{article}

\usepackage[margin=1in]{geometry}
\usepackage[T1]{fontenc}
\usepackage{lmodern}
\usepackage[american]{babel}
\usepackage{csquotes}
\usepackage{setspace}
\usepackage{amsmath,amssymb}
\usepackage{graphicx}
\usepackage{booktabs}
\usepackage{array}
\usepackage[font=small,labelfont=bf]{caption}
\usepackage{etoolbox}
\usepackage{tikz}
\usetikzlibrary{positioning,shapes.geometric,arrows.meta}
\usepackage[style=apa,backend=biber,natbib=true]{biblatex}
\AtEveryBibitem{\clearlist{location}}
\usepackage{xurl}
\usepackage[colorlinks=true,linkcolor=blue!50!black,citecolor=blue!50!black,urlcolor=blue!50!black]{hyperref}

\newcommand{\botrule}{\bottomrule}
\newcommand{\tablenote}[1]{\par\vspace{4pt}{\scriptsize\raggedright\textit{Note}. #1\par}}
\AtBeginEnvironment{table}{\singlespacing\setlength{\tabcolsep}{3.5pt}}
\AtBeginEnvironment{figure}{\singlespacing}
\usepackage[section]{placeins}

\begin{document}

\begin{center}
{\Large\bfseries Regional Integration of Landlocked Small Open Economies: Empirical Evidence from Mongolia, Central Asia and Caucasus\par}
\bigskip
{\large Tumendelger Lkhagvasuren\textsuperscript{a} \quad Khorloo Yundendorj\textsuperscript{a,*}\par}
\medskip
{\small\textsuperscript{a}Graduate School, University of Finance and Economics, Ulaanbaatar, Mongolia\par}
\medskip
{\small \href{mailto:tumendelger.l@ufe.edu.mn}{tumendelger.l@ufe.edu.mn} (ORCID \href{https://orcid.org/0009-0002-0702-5588}{0009-0002-0702-5588}) \quad \href{mailto:khorloo.yu@ufe.edu.mn}{khorloo.yu@ufe.edu.mn}\par}
{\small \textsuperscript{*}Corresponding author\par}
\medskip
{\small Preprint, December 2026\par}
\end{center}

\begin{singlespace}
\section*{Abstract}
\noindent Small landlocked economies must decide whether, and how, to integrate with nearby regional blocs. Readiness tests rarely ask whether a candidate's alignment comes from regional links or from shared world shocks. A simple decomposition shows why this matters: for commodity exporters, the specialization that synchronizes their cycles also limits their trade. This article tests that proposition on Mongolia, a commodity exporter between China and Russia, and the eight economies of the Caucasus and Central Asia (CCA). Using IMF, World Bank and UN Comtrade data for 1990--2025, it combines a block-bootstrap coherence test across six business-cycle measures, repeated net of world and neighbor shocks; Poisson pseudo-maximum-likelihood gravity; product-level complementarity indices; permutation tests across all country pairs; and an ex ante simulation of Mongolia's 2026 interim agreement with the Eurasian Economic Union (EAEU). On no business-cycle measure is Mongolia significantly less aligned with the CCA than the members are with one another, but about half of this alignment reflects common exposure to commodity prices and large partners. Mongolia's exports to the region reach only about one-sixth of the gravity norm, because mineral fuels, ores and gold, 91\% of its exports, match little of what the CCA imports. Across all 36 pairs of the nine economies, co-movement is unrelated to bilateral trade, and complementarity falls with commodity dependence. Preferences as strong as EAEU membership would close only about 18\% of Mongolia's export gap. For small commodity exporters, trade facilitation, standards cooperation and transport corridors offer more than a customs or monetary union.

\medskip
\noindent\textbf{Keywords:} regional integration; business-cycle synchronization; structural gravity; trade complementarity; optimum currency areas; small open economies; Mongolia; Central Asia
\end{singlespace}

\section{Introduction}\label{sec:intro}

Mongolia is a small, landlocked commodity exporter wedged between two large neighbors. In 2024 it exported US\$15.8 billion of goods, 91\% of them to China \citep{WTO2025}; coal, copper concentrate and gold made up almost four-fifths of exports, and China and Russia supplied 64\% of imports. This concentration ties Mongolia's growth to one buyer and a few world prices \citep{DoojavCovid2023,GylfasonNganou2025}. As geoeconomic fragmentation raises the cost of depending on a few partners \citep{Aiyar2023,Gopinath2025}, closer ties with the Caucasus and Central Asia (CCA) are often proposed as a hedge. The eight CCA economies share Mongolia's landlocked geography, socialist institutional legacy and dependence on primary commodities, and most of them sit with Mongolia in the Central Asia Regional Economic Cooperation (CAREC) program. Policy has moved: Mongolia's interim trade agreement with the Eurasian Economic Union (EAEU), signed in June 2025, entered into force on 22 July 2026 and cuts or removes duties on 367 tariff lines for an initial three years \citep{EEC2026}.

This article asks two questions. Is Mongolia aligned closely enough with the CCA economies to take part in regional integration, judged by business cycles, external shocks, prices, exchange rates, income, institutions and trade structure? And how much trade could integration create, and in what form? The questions matter beyond Mongolia. Small economies on the margins of regional blocs increasingly choose between joining a bloc, negotiating selective agreements and staying non-aligned \citep{DadushDominguezProst2023,Baur2025}, and the evidence on which choice pays is thin.

The article answers by benchmarking Mongolia against the region itself, with a coherence test of business cycles and its residual version, directional structural gravity estimated by Poisson pseudo-maximum likelihood (PPML), product-level indices and an ex ante simulation of the interim agreement.

The results fit together. Mongolia is not detectably less aligned with the CCA than the members are with one another, but about half of this alignment reflects common exposure to world commodity prices and to China and Russia. Its exports to the region are only about one-sixth of the gravity norm, because Mongolia exports mineral fuels, ores and gold, which the CCA economies produce rather than import. The specialization that makes Mongolia and the CCA move together also leaves them little to sell each other.

The article makes three contributions.
\begin{itemize}
\item \textbf{A proposition on borrowed alignment, and a test of it.} A decomposition of output gaps shows that, for commodity exporters, the specialization that synchronizes their cycles also limits their trade, so standard readiness tests overstate how far integration can deepen alignment \citep{FrankelRose1998,Kose2003}. Residual coherence and a variance decomposition test this for Mongolia, and permutation tests over all 36 pairs of the nine economies show that the pattern is regional: co-movement is unrelated to bilateral trade, unlike in broad samples \citep{BaxterKouparitsas2005}, and complementarity falls with commodity dependence.
\item \textbf{A regional benchmark with inference.} Candidates for a union are usually compared with an external union or an ideal, and studies of euro-area candidates compared correlations without a formal test \citep{FidrmucKorhonen2006}. Here Mongolia is compared with the members of the group it would join, with bootstrap intervals, leave-one-member-out checks and six trend--cycle filters \citep{Hamilton2018,Kamber2025}.
\item \textbf{A directional, product-level account of the trade gap.} Earlier work on the region estimated aggregate trade potential \citep{Wani2024} or ex post effects of the EAEU \citep{Cerqua2024}. Combining directional gravity, complementarity indices, a product-level upper bound and an ex ante simulation shows that Mongolia's export gap is a product-mix problem more than a trade-cost problem.
\end{itemize}
The article also extends the literature on CCA integration \citep{IMF2018,IMF2025,Pomfret2021} to a small economy that borders only two large powers, and it states the necessary conditions for each stage of integration (Table~\ref{tab:conditions}).
\section{Literature Review}\label{sec:lit}

\subsection{Small Open Economies and Regional Integration}

A small open economy takes world prices and foreign demand as given \citep{GaliMonacelli2005,Demidova2024}. For developing commodity exporters, terms-of-trade shocks are the dominant external disturbance \citep{Mendoza1995,SchmittGroheUribe2018}, amplified by specialization in commodities \citep{Kohn2021}, and small states are more volatile because they are more open and specialized \citep{EasterlyKraay2000}. They seek regional agreements for market access, credibility and insurance as much as for lower tariffs \citep{PerroniWhalley2000}, but agreements among small, low-income economies yield limited gains, risk trade diversion and can make incomes diverge \citep{Venables2003,SchiffWinters2003}. Customs-union theory weighs trade creation against diversion \citep{Viner1950}; gains are larger among complementary partners that already trade heavily \citep{Meade1955,Frankel1995}, and deeper stages require more convergence \citep{Balassa1961}. Agreements roughly double members' trade once their endogeneity is controlled for \citep{BaierBergstrand2007,NagengastYotov2025}, and deep agreements create more trade and divert less than shallow ones \citep{Mattoo2022,Dhingra2023}.

These gains now accrue in a fragmenting world. Trade between geopolitical blocs has fallen since 2022 \citep{Gopinath2025,Aiyar2023}, while non-aligned ``connector'' economies have expanded their exports \citep{Fajgelbaum2024,Freund2024}, and sanctions on Russia have reshaped Eurasian trade, partly through rerouting via the CCA \citep{ItskhokiRibakova2024,Chupilkin2026}. For Mongolia, whose ``third neighbor'' policy seeks partners beyond China and Russia, these forces raise the value of diversification but also the cost of being drawn into a bloc.

\subsection{Gravity, Trade Costs and Landlocked Economies}

Structural gravity relates bilateral trade to economic size and to trade costs relative to each country's multilateral resistance \citep{AndersonVanWincoop2003}. PPML with exporter-year and importer-year fixed effects handles zero flows and is consistent with structural gravity \citep{SantosSilva2006,Fally2015,Yotov2016,LarchYotov2024}, whereas log-like transformations of outcomes with zeros yield estimates that depend on units \citep{ChenRoth2024}. A gap between actual and predicted trade signals unused potential only if the model captures the relevant trade costs \citep{Egger2002}.

For landlocked economies, border and transit costs outweigh tariffs \citep{LimaoVenables2001,Faye2004,Arvis2010}: in Central Asia landlockedness cuts trade by more than 80\% \citep{Raballand2003}, and better facilitation would raise intraregional trade more than tariff cuts \citep{FelipeKumar2012,Djankov2010}. Corridors raise trade and income when complementary policies let firms use them \citep{deSoyres2020,Bird2020}. Since 2022 the Trans-Caspian ``Middle Corridor'' has gained traffic \citep{Rentschler2025,AlamBlancas2026,OECD2025}, and the China--Mongolia--Russia corridor has gained importance for Russian trade \citep{DondokovNamzhilova2023,Rygzynov2023}. Among CAREC members, regional agreements have raised the trade of Kazakhstan and Uzbekistan but not Mongolia's \citep{MasoodAhmed2023}, and among Asian landlocked developing countries EAEU membership is associated with higher exports \citep{Sodnomdavaa2026}.

\subsection{Currency Areas and Business-Cycle Synchronization}

The theory of optimum currency areas (OCA) weighs the loss of an independent exchange rate against the gains from a common currency: factor mobility \citep{Mundell1961}, openness \citep{McKinnon1963} and diversification \citep{Kenen1969} reduce the costs, and prospective members should face symmetric shocks \citep{BayoumiEichengreen1993}. Whether the criteria are endogenous is contested: trade raises co-movement \citep{FrankelRose1998}, but it can also deepen specialization and make shocks asymmetric \citep{Krugman1993}, as European regions have shown since 2005 \citep{BeckOkhrimenko2025}. In broad samples bilateral trade is the most robust determinant of co-movement \citep{BaxterKouparitsas2005}, and similar production structures add to it \citep{Imbs2004}. The best candidates for a union are small, open economies that trade heavily with a large, stable anchor \citep{AlesinaBarro2002}.

Evidence from emerging regions is mixed: the African evidence supports some monetary unions and not others \citep{GammadigbeDioum2022,MatteraFranses2023,Alemu2025}, and Southeast Asia remains far from an OCA \citep{Hafner2024}. Trade, finance and policy similarity jointly drive synchronization \citep{LeeParkPyun2024}, value chains transmit cycles \citep{diGiovanni2010,Yu2023}, and common trade partners synchronize cycles without bilateral trade \citep{Azcona2022,Kang2025,KimShin2025}. The Central and Eastern European candidates for the euro area are the closest precedent for comparing a candidate with existing members \citep{FidrmucKorhonen2006,Fidrmuc2004}, while the Gulf Cooperation Council shows that common commodity exposure does not make supply shocks symmetric \citep{AbuQarnAbuBader2008}. Measurement adds a further layer: the Hodrick--Prescott (HP) filter can create spurious cycles \citep{Hamilton2018}, its alternatives have their own distortions \citep{QuastWolters2022,PhillipsShi2021,Biolsi2023}, and around the pandemic all of them produce artificial swings \citep{Kamber2025}. Synchronization results therefore need to hold across filters and outside the pandemic years.

\subsection{Common Shocks and Commodity Exporters}

Measured co-movement is an ambiguous signal of integration. A world factor dominates regional factors in most countries \citep{Kose2003}, and business cycles converged within groups of emerging economies without formal integration \citep{KoseOtrokPrasad2012}. For commodity exporters, world prices account for about a third of output fluctuations on average and much more in some \citep{FernandezEtAl2017,DrechselTenreyro2018}, acting through wealth, wage-cost and spread channels amplified by global dollar cycles \citep{Benguria2024,ObstfeldZhou2022}. A Chinese slowdown lowers output across commodity exporters \citep{ChatterjeeSaraf2024}, and inflation has a large global component \citep{Ha2023,Andriantomanga2025}. Two commodity exporters may therefore show correlated cycles simply because they face the same world.

For such economies the exchange rate is the main shock absorber: terms-of-trade shocks have larger output effects under pegs \citep{Broda2004,EdwardsLevyYeyati2005}, and commodity busts cost less output under flexible rates \citep{CespedesVelasco2012,AlSadiq2021}. In Mongolia, commodity prices, global liquidity and China's economy drive the business cycle, and monetary and fiscal policy respond to commodity prices \citep{Kitano2022,Doojav2023,DoojavCovid2023,DoojavDamdinjav2023,Doojav2026}.

\subsection{Convergence, Structure and Complementarity}

Income convergence is the other pillar of integration. $\beta$-convergence is necessary but not sufficient for $\sigma$-convergence \citep{BarroSala1992}, and unconditional convergence in global data is slow for some countries \citep{Kremer2022,Muller2022}. Whether natural resources are a curse depends on institutions \citep{RodrikEtAl2004,vanderPloeg2011,Venables2016} and on linkages into other export sectors \citep{SavonaBontadini2023,OlveraSpinola2025}; for Mongolia, the potential for diversification lies in livestock-based processing and in sectors with strong input--output linkages \citep{GylfasonNganou2025,Dagys2026,Dagys2025}.

Product structure also bounds how much two economies can trade. Trade complementarity, the match between one economy's export basket and another's import basket \citep{Michaely1996}, and export similarity, the overlap of two export baskets \citep{FingerKreinin1979}, are standard ex ante indicators of the scope for preferential trade; recent work applies them to Central and South Asia \citep{Wani2024} and combines them with structural gravity \citep{Tang2024}. Complementarity between Mongolia and the CCA has not been measured.

\subsection{Integration in the CCA and the Place of Mongolia}

CCA integration is wide but shallow. The region combines the free trade area of the Commonwealth of Independent States (CIS), the EAEU customs union, project-based cooperation through CAREC and partner-led corridors \citep{LibmanVinokurov2012,Pomfret2019,Pomfret2021}. Trade among the former Soviet republics long stayed above gravity predictions \citep{DjankovFreund2002}; Mongolia, a member of the Council for Mutual Economic Assistance but never a Soviet republic, lacks these links. Non-tariff barriers in the region are nearly twice the advanced-economy level \citep{IMF2025}. Ex post evaluations find no significant effect of the 2010 customs union but more positive effects of later EAEU steps \citep{Cerqua2024}, gains concentrated in some members and sectors \citep{Adarov2023,Kumari2026}, modest trade diversion \citep{Isakova2016} and a union that works mainly as a free trade area \citep{Pomerlyan2024}; public support has weakened \citep{Arynov2026}. The EAEU's agreement with Iran is the closest precedent for its interim agreement with Mongolia \citep{AdarovGhodsi2021}. Research on Mongolia's trade concentrates on coal exports to China \citep{Rentsendorj2026}; its trade with the CCA has received almost no attention.

\subsection{Research Gaps}

The literature leaves four gaps. No study has assessed Mongolia's alignment with the CCA on the OCA and convergence criteria. The comparison of a candidate with existing members \citep{FidrmucKorhonen2006} has not been formalized as a test with inference. Studies of commodity exporters rarely ask whether symmetric shocks come from regional links or shared external exposure, or whether the determinants of co-movement found in broad samples hold where bilateral trade is negligible. And there is no benchmark for Mongolia--CCA trade, by direction and product, against which the 2026 interim agreement can be judged.

\section{Conceptual Framework and Hypotheses}\label{sec:framework}

The literature implies that the conditions a small open economy must meet depend on how deeply it integrates (Table~\ref{tab:conditions}). The shallowest stage covers trade facilitation, corridors and a free trade area, and it has three necessary conditions. There must be trade to gain: partners' import demand must match what the small economy can supply, and trade costs must let it flow (C1). Goods must be able to move through feasible transit routes and agreements (C2). And the arrangement must be legally compatible with existing customs unions and WTO commitments (C3). A customs union adds substantial existing trade with the members (C4) and a common customs territory whose external tariff suits the small economy's main outside partners (C5). A common market adds convergence in income and institutions (C6). A monetary union adds the OCA criteria: synchronized cycles and symmetric shocks (C7), converged inflation and exchange-rate behavior (C8), and alternative adjustment mechanisms such as factor mobility, fiscal transfers or an anchor currency (C9). For a small commodity exporter, C7 needs a strict reading, which a simple decomposition makes precise. Let economy $i$'s output gap be
\begin{equation}
y_{it}=\lambda_i' f_t+u_{it}, \label{eq:decomp}
\end{equation}
where $f_t$ collects common external factors (world output, commodity prices and the cycles of China and Russia), $\lambda_i$ is $i$'s exposure to them and $u_{it}$ is the remainder, uncorrelated with $f_t$. The covariance of two output gaps is then $\lambda_i'\Sigma_f\lambda_j+\operatorname{cov}(u_{it},u_{jt})$. Regional integration can act only on the second term, through bilateral trade and finance \citep{FrankelRose1998}; the first is set by each economy's exposure to the world.

\medskip
\noindent\textbf{Proposition.} (i) Among economies whose exposures $\lambda_i$ are large and alike, measured synchronization overstates the alignment that regional integration can sustain or deepen; the relevant statistic is the correlation of the $u_{it}$. (ii) The specialization that makes exposures large also lowers the scope for trade: economies that export primary commodities and import manufactures have little to sell one another. A commodity exporter can therefore meet C7 as measured while failing C1 and C4: it is aligned without being integrated.
\medskip

\noindent Part (i) does not deny that symmetric shocks lower the cost of a common policy. It implies that symmetry of external origin depends on unchanged exposures and offers no insurance within the group, because all members are hit at once.

\begin{table}[htbp]
\centering
\caption{Necessary conditions for a small open economy to integrate with a regional group, by stage}\label{tab:conditions}%
\footnotesize
\begin{tabular}{@{}>{\raggedright\arraybackslash}p{2.1cm}>{\raggedright\arraybackslash}p{5.3cm}>{\raggedright\arraybackslash}p{3.6cm}>{\raggedright\arraybackslash}p{3.2cm}@{}}
\toprule
Stage & Necessary condition & Basis & Test in this article \\
\midrule
Functional integration and free trade area & C1 Trade to gain: import demand that matches the candidate's exports; trade below the gravity norm & \citealp{Viner1950}; \citealp{Michaely1996}; \citealp{AndersonVanWincoop2003} & Gravity (H3); complementarity (H4) \\
 & C2 Transit and connectivity: feasible routes and transit agreements & \citealp{LimaoVenables2001}; \citealp{Faye2004} & Geography; logistics \\
 & C3 Legal compatibility with customs unions and WTO commitments & \citealp{Balassa1961}; \citealp{Tarr2016} & Institutional setting \\
\midrule
Customs union & C4 Substantial existing trade with the members & \citealp{Meade1955}; \citealp{SchiffWinters2003} & Regional trade shares \\
 & C5 Common customs territory; external tariff that suits main outside partners & \citealp{Isakova2016}; \citealp{Tarr2016} & Borders; export destinations \\
\midrule
Common market & C6 Convergence in income and institutions & \citealp{Venables2003}; \citealp{RodrikEtAl2004} & Income trend; governance (H1) \\
\midrule
Monetary union & C7 Synchronized cycles and symmetric shocks arising from regional links & \citealp{Mundell1961}; \citealp{FrankelRose1998}; \citealp{Kose2003} & Coherence (H1); residual coherence (H2) \\
 & C8 Convergence of inflation and exchange-rate behavior & \citealp{Broda2004}; \citealp{Ilzetzki2022} & Coherence test (H1) \\
 & C9 Alternative adjustment: factor mobility, fiscal transfers or an anchor & \citealp{Kenen1969}; \citealp{AlesinaBarro2002} & Qualitative assessment \\
\botrule
\end{tabular}
\tablenote{Conditions are cumulative: each stage requires the conditions of the stages above it in the table as well as its own.}
\end{table}

Four hypotheses follow from the review and the framework.

\begin{itemize}
\item \textbf{H1 (alignment).} Mongolia's business cycles, external shocks, inflation, exchange rate, income dynamics and institutions are at least as closely aligned with the CCA economies as these economies are with one another.
\item \textbf{H2 (external origin).} Where Mongolia is aligned with the CCA, the alignment reflects common external factors (world output, world commodity prices and the cycles of China and Russia) rather than links within the region.
\item \textbf{H3 (trade gap).} Mongolia trades with the CCA economies less than economic size, distance and the other characteristics of each pair predict.
\item \textbf{H4 (complementarity).} Mongolia's exports match CCA import demand less closely than the members' exports match one another's import demand.
\end{itemize}

\begin{figure}[htbp]
\centering
\includegraphics[width=\textwidth]{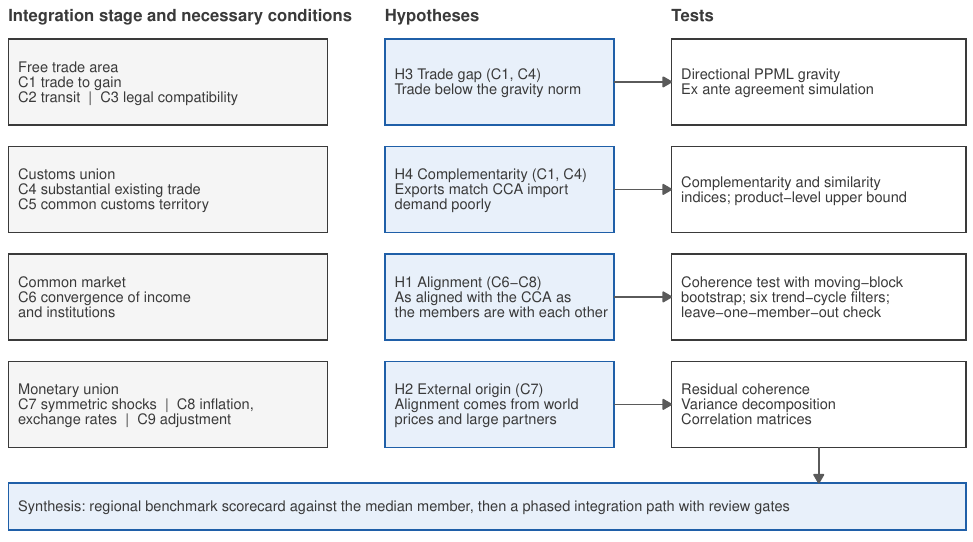}
\caption{Analytical framework: conditions for integration (Table~\ref{tab:conditions}), hypotheses, tests and where the evidence is reported.}\label{fig:framework}
\end{figure}

\noindent H1 bears on conditions C6--C8, H2 on the substantive reading of C7, and H3 and H4 on C1 and C4. H2 tests part (i) of the Proposition and H3--H4 part (ii). Figure~\ref{fig:framework} links each condition to its hypothesis, test and evidence.

\section{Data and Methods}\label{sec:method}

\subsection{Data}\label{sec:data}

The sample covers Mongolia, the eight CCA economies (Armenia, Azerbaijan, Georgia, Kazakhstan, the Kyrgyz Republic, Tajikistan, Turkmenistan and Uzbekistan), China and Russia, with annual data for 1990--2025 (Table~\ref{S-tab:data}). Income, prices and exchange rates come from the IMF World Economic Outlook and exchange-rate statistics \citep{IMFWEO2026}, and real output and the terms of trade from the World Development Indicators \citep{WDI2026}. Governance comes from the Worldwide Governance Indicators \citep{Kaufmann2011}, logistics from the Logistics Performance Index \citep{Arvis2023}, and world commodity prices from the IMF primary commodity price series \citep{IMFPCPS2026}. Bilateral goods trade for 2017--2024 and trade with the world by Harmonized System (HS) 2-digit chapter for 2022--2024 come from UN Comtrade \citep{Comtrade2026}, and bilateral distances and other pair characteristics from the CEPII GeoDist database \citep{MayerZignago2011}. Values for 2025 are partly estimates.

\subsection{Convergence and Synchronization}

Income convergence is assessed by the dispersion of log GDP per capita in purchasing-power parity (PPP) among the nine economies ($\sigma$-convergence). A cross-section of nine is too small for a meaningful $\beta$-convergence regression, so the second measure is the trend in Mongolia's income relative to the CCA median,
\begin{equation}
\ln\left(y_{\text{MNG},t}/\tilde y_{\text{CCA},t}\right) = a + b\,t + u_t, \qquad t = 2000,\dots,2025, \label{eq:trend}
\end{equation}
estimated by ordinary least squares with \citet{NeweyWest1987} standard errors; a negative and significant $b$ indicates divergence.

The business cycle is the percentage deviation of log real GDP per capita from trend. The baseline uses the HP filter \citep{HodrickPrescott1997} with $\lambda=100$:
\begin{equation}
\min_{\{\tau_t\}} \sum_{t=1}^{T}(\ln y_t-\tau_t)^2+\lambda\sum_{t=2}^{T-1}\left[(\tau_{t+1}-\tau_t)-(\tau_t-\tau_{t-1})\right]^2, \qquad c_t = 100(\ln y_t-\tau_t). \label{eq:hp}
\end{equation}
Because no filter dominates, five alternatives are also used: the HP filter with $\lambda=6.25$ \citep{RavnUhlig2002}; the band-pass filters of \citet{BaxterKing1999} and \citet{ChristianoFitzgerald2003}, isolating cycles of 2--8 years; the regression filter of \citet{Hamilton2018} with $h=2$ and $p=2$; and annual growth rates. Synchronization is the Pearson correlation of two economies' cycles over 2000--2025; 10-year rolling correlations and a pre-pandemic window (2000--2019) show whether the common shock of 2020 drives the results. External shocks are measured, in the spirit of \citet{BayoumiEichengreen1993}, by annual changes in the net barter terms of trade, a reduced-form measure. Inflation is compared with a regional reference value: the mean of the three lowest average inflation rates over 2010--2025 among Mongolia and the CCA, plus 1.5 percentage points. Exchange rates are compared by their cumulative change against the US dollar and the volatility of annual changes.

\subsection{The Coherence Test}\label{sec:coherence}

The coherence test asks whether Mongolia would be an outlier among the existing members. Let $M$ be the set of the eight CCA economies and $x$ a series: the output gap under each of the six cycle measures, terms-of-trade changes, CPI inflation or annual exchange-rate changes. For each economy $i$ in Mongolia and $M$, coherence is its mean correlation with the members other than itself:
\begin{equation}
C_i^{x} = \frac{1}{|M_{-i}|}\sum_{j\in M_{-i}} \rho\!\left(x_i, x_j\right), \qquad M_{-i} = M\setminus\{i\}. \label{eq:coherence}
\end{equation}
The test statistic is the distance between Mongolia and the median member, $D^x = C^x_{\text{MNG}} - \operatorname{med}_{j\in M} C^x_j$. With at most 26 annual observations the correlations are imprecise, so confidence intervals for $D^x$ come from a moving-block bootstrap \citep{Kunsch1989}. Years are resampled in blocks of three, jointly for all economies, which preserves both serial correlation and the cross-section of shocks; $D^x$ is recomputed in each of 1,999 replications. Mongolia is classified as \emph{above} (\emph{below}) the median member when the 90\% interval lies entirely above (below) zero, and as \emph{not distinguishable} otherwise. Because the median of eight members can hinge on a single economy, a leave-one-member-out check repeats the test with each member removed from $M$ in turn.

\subsection{Residual Coherence}\label{sec:residual}

If Mongolia and the CCA move together because they face the same world, their alignment should shrink once common external factors are removed. For each economy $i$ and cycle measure, the output gap is regressed on common factors $f_t$,
\begin{equation}
c_{i,t} = \alpha_i + \gamma_i' f_t + e_{i,t}, \qquad t = 2000,\dots,2025, \label{eq:resid}
\end{equation}
and the coherence test is repeated on the residuals $e_{i,t}$, the empirical counterpart of $u_{it}$ in Equation~\ref{eq:decomp}. Two sets of factors are used: (b) the world output gap and the cycle of real world commodity prices (the IMF all-commodity index deflated by US consumer prices), and (c) these plus the output gaps of China and Russia. All factors are filtered with the same method as the output gaps. Coherence that survives (c) is co-movement that world prices and common partners cannot account for, the part that regional links might explain. The sequential $R^2$ of the two regressions splits the variance of each output gap into three parts: world output and commodity prices, China and Russia in addition, and a remainder. Correlation matrices before and after the regressions, ordered by average-linkage clustering, show which economies move together.

\subsection{Structural Gravity}\label{sec:gravity}

A gravity model predicts how much two economies should trade from their size and the cost of trading between them. Comparing Mongolia--CCA trade with this prediction shows whether the pairs trade less than comparable pairs elsewhere. The model is estimated by PPML:
\begin{equation}
X_{ijt} = \exp\!\left(\pi_{it} + \chi_{jt} + \beta' z_{ijt} + \gamma_X\, \text{MX}_{ij} + \gamma_M\, \text{MM}_{ij}\right)\varepsilon_{ijt}, \label{eq:ppml}
\end{equation}
where $X_{ijt}$ are goods exports from $i$ to $j$ in year $t$. The exporter-year and importer-year fixed effects $\pi_{it}$ and $\chi_{jt}$ absorb economic size and multilateral resistance \citep{AndersonVanWincoop2003,Fally2015}. The vector $z_{ijt}$ contains log distance, contiguity, a common official language, colonial ties, a dummy for pairs of former Soviet republics in the CIS area, a dummy for pairs of EAEU members and a dummy for other trade agreements in force. $\text{MX}_{ij}$ equals one for Mongolia's exports to any CCA economy and $\text{MM}_{ij}$ for its imports from them; a pooled specification uses a single Mongolia--CCA dummy. The gravity norm is the fitted value with $\gamma$ set to zero. It is the trade Mongolia and each CCA economy would have if their bilateral trade followed the pattern of their trade with all other partners, so the ratio of the norm to actual trade is $e^{-\gamma}$. Separate dummies for Mongolia--China and Mongolia--Russia trade ensure that Mongolia's fixed effects reflect its trade with the rest of the world rather than with its two neighbors.

The sample covers 2017--2024 and all pairs that include at least one of the eleven focal economies and any of 218 trading partners (35,245 observations, 11,250 of them zeros). Each flow is taken from the importer's report where available and from the exporter's otherwise, which fills gaps such as Turkmenistan's; flows reported by neither side are zero when either side reported trade that year. Trade agreements are coded from their dates of entry into force (Table~\ref{S-tab:rta}), standard errors are clustered by country pair, and estimation uses the \texttt{fixest} package in R \citep{Berge2018}.

The interim agreement with the EAEU entered into force after the sample ends, so its effect is simulated ex ante. Holding multilateral resistance constant, an agreement with coefficient $b$ raises each covered flow by
\begin{equation}
\Delta X_{ij} = X_{ij}\left(e^{b}-1\right), \label{eq:sim}
\end{equation}
a partial-equilibrium effect in the sense of \citet{Yotov2016}. Setting $b$ to the estimated coefficient on pairs of EAEU members gives an upper bound, for three reasons. The interim agreement covers only 367 tariff lines. The EAEU took effect before the sample begins, so its coefficient comes from differences across pairs rather than changes within them, and it may capture ties among members that the CIS dummy misses. And letting multilateral resistance adjust would dampen the bilateral effect \citep{Yotov2016}. The coefficient on other trade agreements gives a lower reference, and the simulation is repeated with the EAEU coefficient from each robustness variant. The results are conditional scenarios, not forecasts.

\subsection{Complementarity, Similarity and Concentration}\label{sec:compl}

Let $x_{ip}$ be the share of HS chapter $p$ in economy $i$'s exports to the world and $m_{jp}$ its share in $j$'s imports. The trade complementarity index of \citet{Michaely1996} and the export similarity index of \citet{FingerKreinin1979} are
\begin{equation}
\text{TC}_{ij} = 100\left[1-\tfrac{1}{2}\sum_p \left|x_{ip}-m_{jp}\right|\right], \qquad \text{ES}_{ij} = 100\sum_p \min\left(x_{ip},x_{jp}\right). \label{eq:tci}
\end{equation}
$\text{TC}_{ij}$ equals 100 when $i$'s exports match $j$'s imports exactly and 0 when they share no chapter; $\text{ES}_{ij}$ equals 100 when two export baskets are identical. Export concentration is the Herfindahl index $\sum_p x_{ip}^2$. As in the coherence test, each economy's value is its mean over the CCA members other than itself, and Mongolia is compared with the median member. Shares are averaged over 2022--2024 where available; Mongolia reports to UN Comtrade for 2022--2023, and Turkmenistan's trade is measured from its main partners' mirror reports. Finally, an upper bound on what Mongolia could sell the region takes, for each chapter, the smaller of Mongolia's exports to the world and the CCA economies' combined imports from the world: $B=\sum_p \min\left(X^{W}_{\text{MNG},p}, M^{W}_{\text{CCA},p}\right)$. It shows whether regional demand or Mongolian supply limits each product. The bound is a ceiling, not a forecast: it assumes the region would source from Mongolia everything it now imports in a chapter, up to what Mongolia now exports.

To test whether the Proposition holds beyond Mongolia, the same measures are compared across the 36 pairs of the nine economies. Co-movement, raw and residual, is related to bilateral trade intensity, $T_{ij}=(X_{ij}+X_{ji})/(X_i+M_i+X_j+M_j)$ over 2017--2024 \citep{BaxterKouparitsas2005}, and complementarity to joint commodity dependence, the geometric mean of the two economies' export shares of minerals, fuels and metals. Because pairs that share an economy are not independent, $p$-values for these rank correlations come from 9,999 permutations of economy labels \citep{Krackhardt1988}.

\section{Results}\label{sec:results}

\subsection{Stylized Facts}\label{sec:facts}

Mongolia resembles the CCA in structure (Table~\ref{S-tab:structure}) but barely trades with it (Table~\ref{S-tab:trade}; Figure~\ref{fig:gravgap}). Its trade with all eight CCA economies averaged US\$98 million a year in 2022--2024, 0.4\% of its goods trade, against 71\% with China and 8\% with Russia; the median CCA economy conducts 10.5\% of its trade with the other members. Kazakhstan accounts for most of Mongolia's regional trade, and Mongolia runs a large deficit with the region, importing food, fuel and consumer goods and exporting mainly livestock products. Flows are growing from a tiny base \citep{ERI2026}; exports to Uzbekistan, mostly sheep-derived products, more than quadrupled in 2025 \citep{InvestMongolia2026}.

\subsection{Income Convergence}

\begin{figure}[htbp]
\centering
\includegraphics[width=0.88\textwidth]{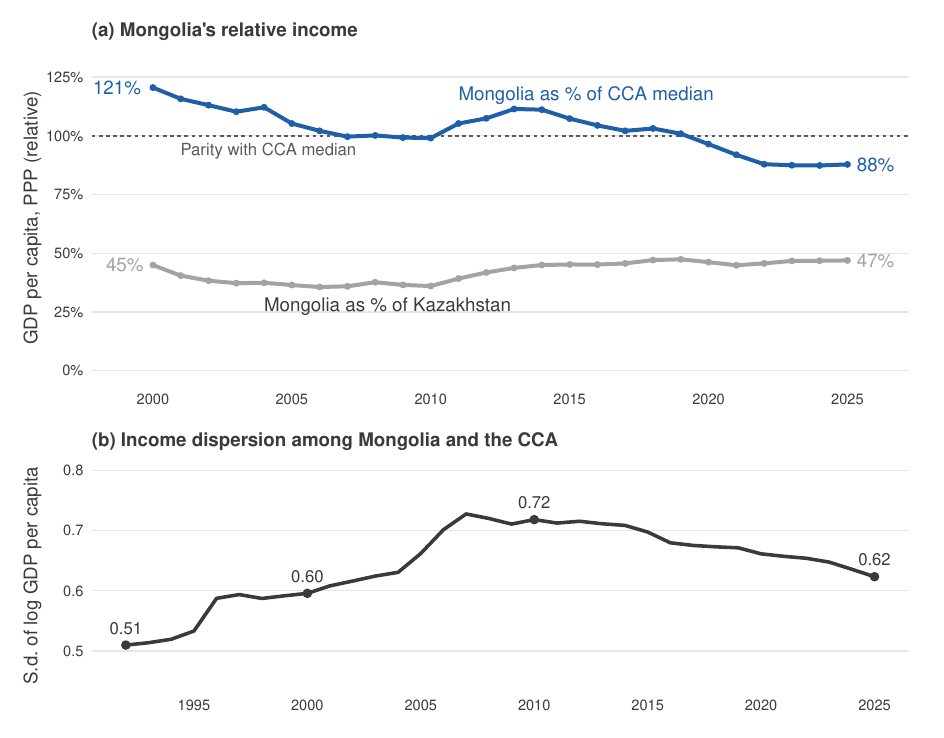}
\caption{Income convergence. (a) Mongolia's GDP per capita (PPP) as a percentage of the CCA median and of Kazakhstan, 2000--2025. (b) Standard deviation of log GDP per capita (PPP) among Mongolia and the eight CCA economies, 1992--2025. Source: IMF World Economic Outlook; authors' calculations.}\label{fig:income}
\end{figure}

\begin{figure}[htbp]
\centering
\includegraphics[width=0.88\textwidth]{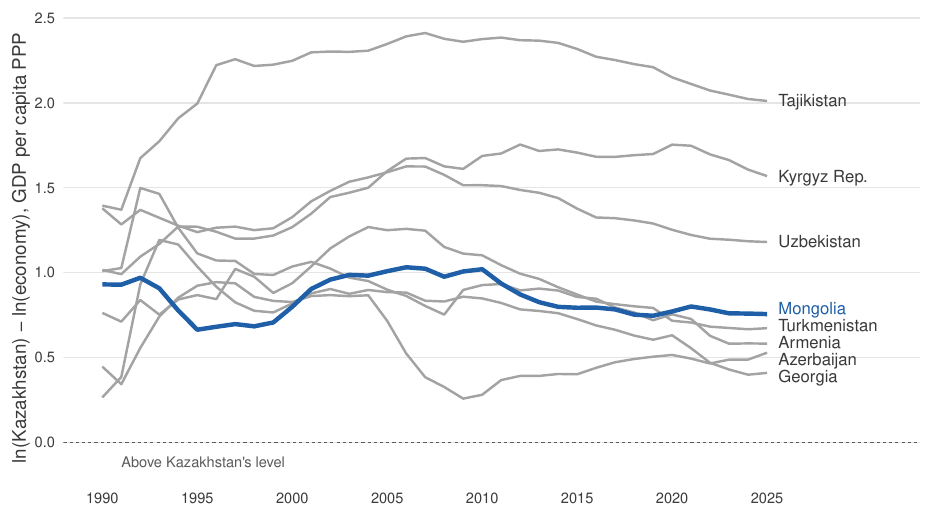}
\caption{Log income gap with Kazakhstan, the richest economy in the region: log GDP per capita (PPP) of Kazakhstan minus that of each economy, 1990--2025. A falling line means catching up. Source: IMF World Economic Outlook; authors' calculations.}\label{fig:incgap}
\end{figure}

Mongolia is not catching up with the CCA. Its PPP income per head grew 4.6\% a year over 2000--2025, seventh of the nine economies, and fell from 121\% of the CCA median in 2000 to 88\% in 2025 (Figure~\ref{fig:income}). The trend in Equation~\ref{eq:trend} confirms the divergence: Mongolia's income relative to the CCA median fell by 0.94\% a year (Newey--West standard error 0.17, $p$ $<0.001$). The group as a whole shows no convergence either: the dispersion of log income rose from 0.51 in 1992 to 0.72 in 2010 and fell only to 0.62 by 2025, above its 2000 level of 0.60 (Figure~\ref{fig:income}b).\footnote{A cross-section $\beta$-convergence regression for the nine economies gives a coefficient of $-$0.12 (robust standard error 0.32, $p=0.73$) but has little power with nine observations.} The ranking has turned against Mongolia. In 2000 only Kazakhstan among the CCA economies had a higher PPP income per head; by 2025 five did, as Armenia, Azerbaijan, Georgia and Turkmenistan overtook it (Figure~\ref{fig:incgap}).

\subsection{Business-Cycle Synchronization}

\begin{figure}[htbp]
\centering
\includegraphics[width=0.88\textwidth]{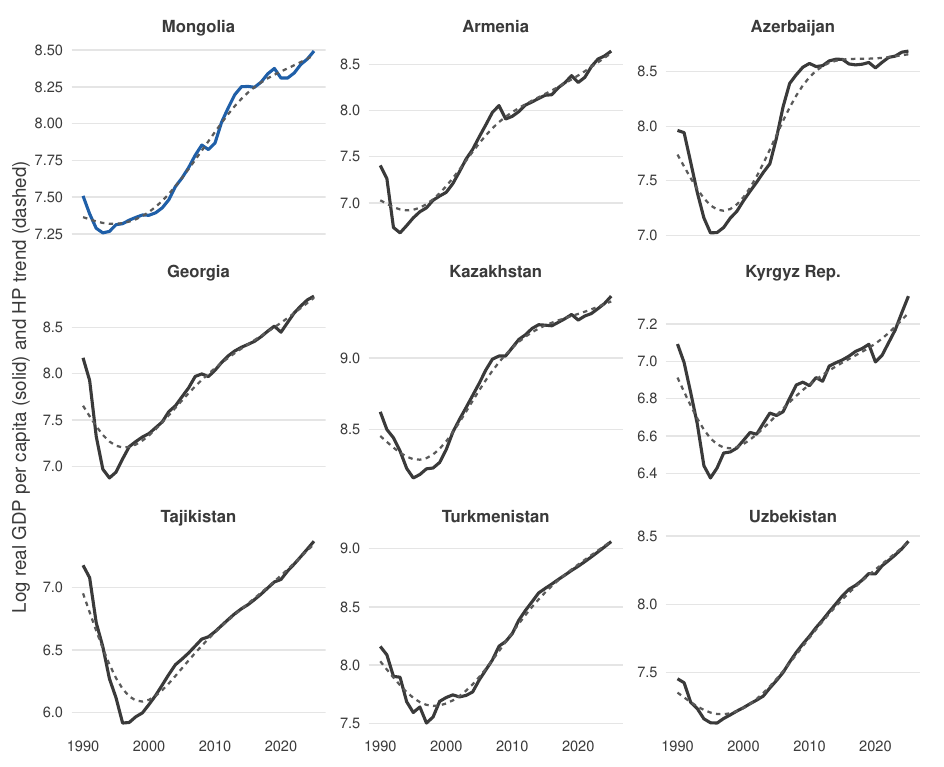}
\caption{Log real GDP per capita (solid) and its Hodrick--Prescott trend (dashed, $\lambda=100$), 1990--2025; Mongolia in blue. Source: World Bank WDI; authors' calculations.}\label{fig:hptrend}
\end{figure}

\begin{figure}[htbp]
\centering
\includegraphics[width=0.88\textwidth]{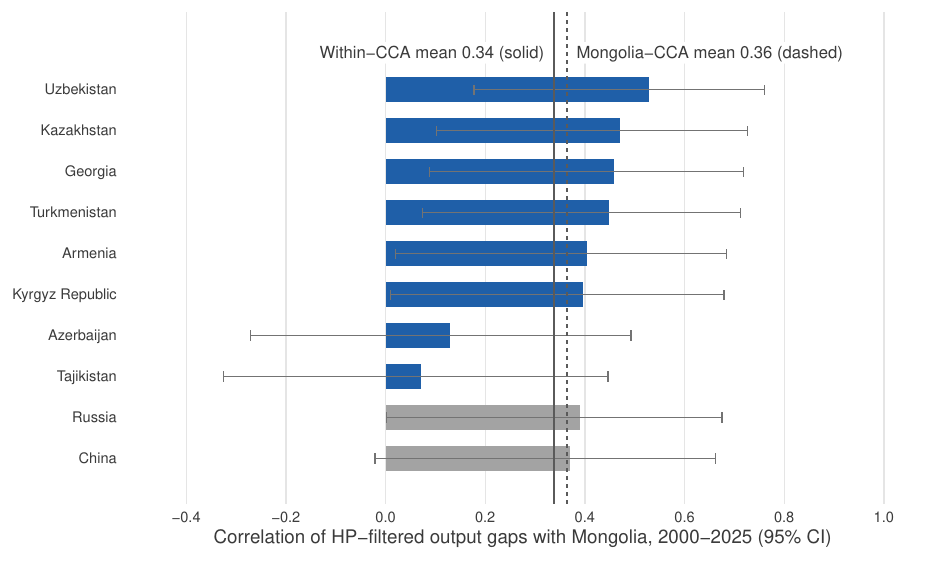}
\caption{Correlation of Mongolia's output gap (HP filter, $\lambda=100$) with each partner, 2000--2025, with 95\% confidence intervals. Dashed line: mean over the eight CCA partners; solid line: mean over the 28 pairs of CCA economies. Source: authors' calculations.}\label{fig:bcs}
\end{figure}

\begin{figure}[htbp]
\centering
\includegraphics[width=0.88\textwidth]{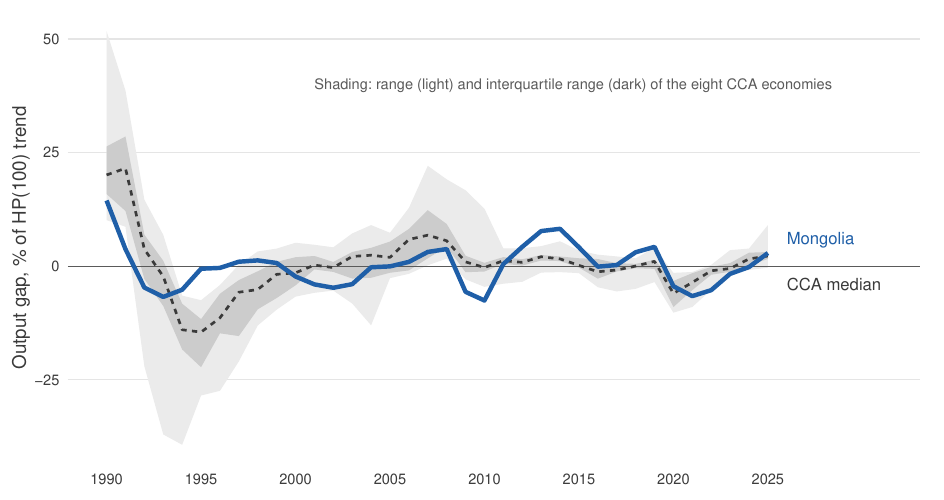}
\caption{Output gaps (HP filter, $\lambda=100$), 1990--2025: Mongolia against the median, interquartile range and full range of the eight CCA economies. Source: World Bank WDI; authors' calculations.}\label{fig:gaps}
\end{figure}

The trends behind the output gaps (Figure~\ref{fig:hptrend}) show a shared history: a transition collapse in the early 1990s, shallower in Mongolia, recovery from about 2000 and Mongolia's mining boom of the early 2010s. Mongolia's business cycle moves with the CCA about as closely as the CCA economies move with one another. The correlation of Mongolia's HP-filtered output gap with CCA partners averages 0.36 over 2000--2025, against 0.34 for the 28 pairs of CCA economies, and the correlations with China (0.37) and Russia (0.39) are of the same order (Figure~\ref{fig:bcs}; Table~\ref{S-tab:bcs}). Across the six cycle measures the mean Mongolia--CCA correlation ranges from 0.36 to 0.57 and the within-CCA mean from 0.32 to 0.38. In most years Mongolia's output gap lies inside the CCA range, but it is more volatile, with a standard deviation of 4.3\% of trend against 3.6\% for the median CCA economy, and it departs most from the region during the 2009--2010 downturn and the 2012--2014 mining boom (Figure~\ref{fig:gaps}).

\begin{figure}[htbp]
\centering
\includegraphics[width=0.88\textwidth]{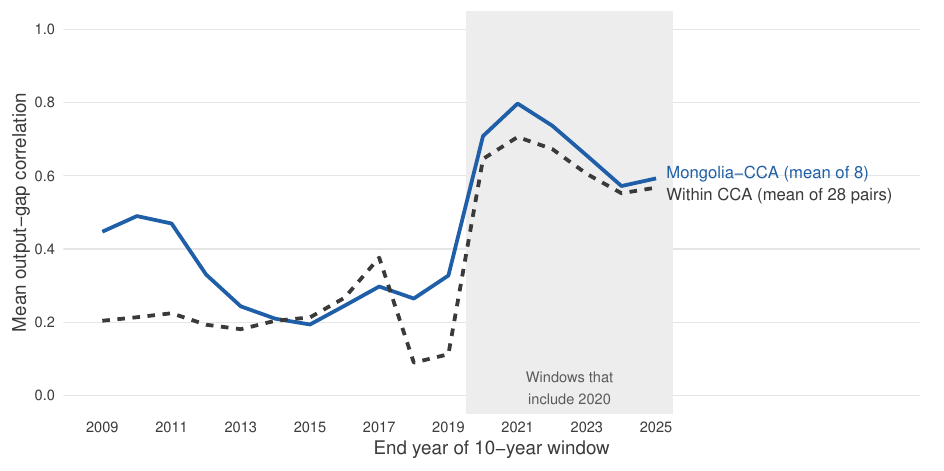}
\caption{Ten-year rolling mean correlations of HP-filtered output gaps: Mongolia with the eight CCA economies, and the 28 pairs of CCA economies. Shaded windows include 2020. Source: authors' calculations.}\label{fig:rolling}
\end{figure}

Synchronization has not risen steadily (Figure~\ref{fig:rolling}). In 10-year windows ending in 2012--2019 the mean Mongolia--CCA correlation ranged between 0.19 and 0.33; it jumped to 0.80 only in windows that include 2020 and eased to 0.59 in the latest window, and the within-CCA correlation followed the same path. Common global shocks, not deeper regional integration, explain the recent rise, consistent with evidence that synchronization strengthens in recessions \citep{KimShin2025}.

\subsection{Is Mongolia an Outlier? The Coherence Test}

\begin{figure}[htbp]
\centering
\includegraphics[width=0.88\textwidth]{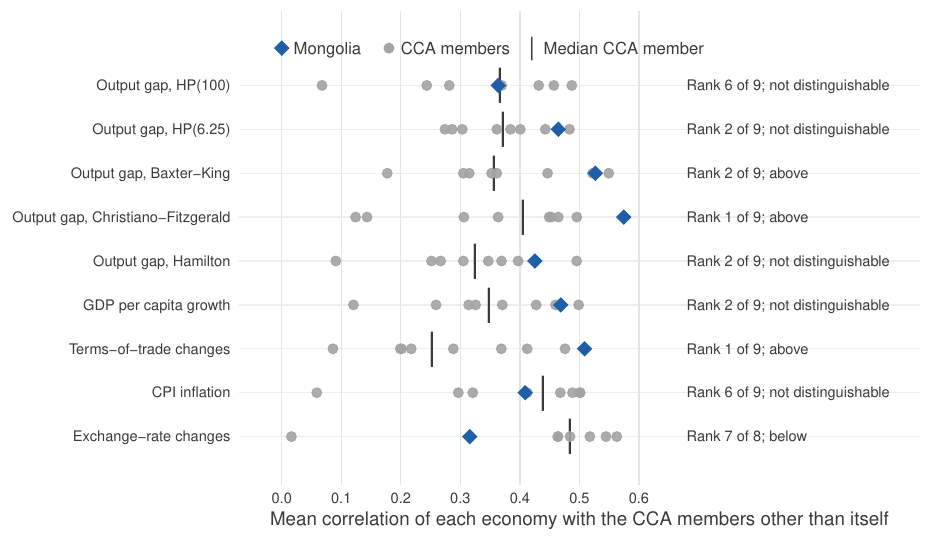}
\caption{Coherence test. Each point is the mean correlation of an economy's series with the CCA members other than itself (Equation~\ref{eq:coherence}); the vertical bar marks the median CCA member. Right-hand labels give Mongolia's rank and bootstrap classification. Source: authors' calculations.}\label{fig:coherence}
\end{figure}

\begin{figure}[htbp]
\centering
\includegraphics[width=0.88\textwidth]{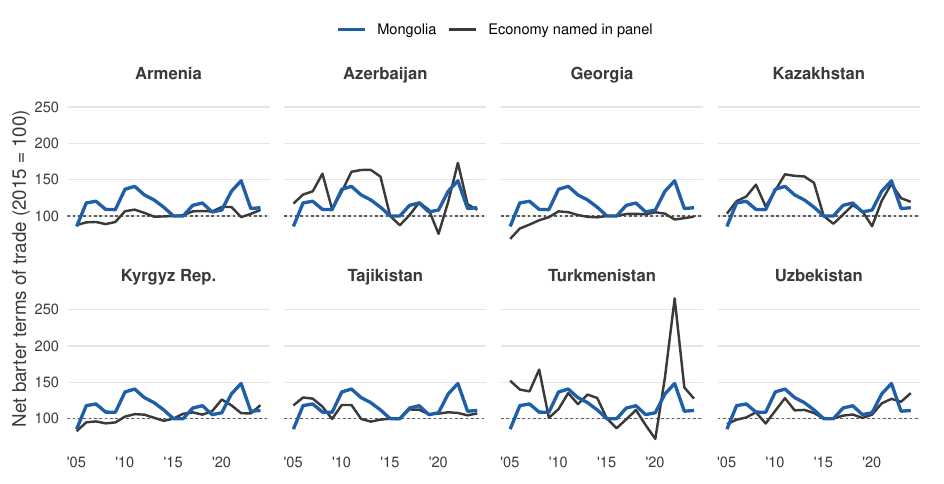}
\caption{Net barter terms of trade (2015 = 100), 2005--2024: each CCA economy against Mongolia. Source: World Bank WDI.}\label{fig:tot}
\end{figure}

Table~\ref{tab:coherence} and Figure~\ref{fig:coherence} apply the coherence test. On business cycles there is no evidence that Mongolia is less aligned than the members. Under the baseline HP filter its coherence with the CCA, 0.36, is almost exactly that of the median member (0.37), and the bootstrap interval for the difference, [$-$0.13, 0.15], is centered on zero. Under the other measures Mongolia ranks first or second of nine and is significantly above the median member under two of them; under none is it significantly below. On terms-of-trade shocks Mongolia is the most aligned economy in the group, with coherence of 0.51 against 0.25 for the median member (90\% interval for the difference [0.10, 0.28]). Mongolia's inflation coherence (0.41 against 0.44) is within sampling error of the median. Its exchange-rate coherence (0.32 against 0.48) ranks seventh of eight and is significantly below the median, because the togrog has depreciated gradually since 2011 while the tenge, the manat and the sum fell in large steps. The test has limited power. With nine economies and at most 26 years, the 90\% intervals have half-widths of 0.09--0.22, so smaller differences from the median member cannot be detected. ``Not distinguishable'' therefore means that the data cannot separate Mongolia from the median member, not that the two are equally aligned. The classifications hold with blocks of two or four years (Table~\ref{S-tab:cohrobust}); ending the sample in 2019 strengthens the business-cycle result, while the exchange-rate shortfall is the least robust finding. No single member drives the comparison: removing each CCA economy in turn leaves the verdict unchanged in 62 of 72 cases, but the exchange-rate verdict survives in only four of eight (Table~\ref{S-tab:jackknife}; Figure~\ref{S-fig:jackknife}). Figure~\ref{fig:tot} shows the terms-of-trade result directly: Mongolia's index rises and falls with those of the oil exporters Kazakhstan and Azerbaijan, peaking in the early 2010s and again in 2022.

\begin{table}[htbp]
\centering
\caption{Coherence test: Mongolia's alignment with the CCA against the members' alignment with each other}\label{tab:coherence}%
\scriptsize
\begin{tabular*}{\textwidth}{@{\extracolsep\fill}lcrrcrcl@{}}
\toprule
Dimension & Years & Mongolia & Median & Rank & $D$ & 90\% CI & Verdict \\
\midrule
Output gap, HP(100) & 2000--25 & 0.36 & 0.37 & 6 of 9 & 0.00 & [$-$0.13, 0.15] & Not distinguishable \\
Output gap, HP(6.25) & 2000--25 & 0.46 & 0.37 & 2 of 9 & 0.09 & [$-$0.02, 0.21] & Not distinguishable \\
Output gap, Baxter--King & 2000--22 & 0.53 & 0.36 & 2 of 9 & 0.17 & [0.02, 0.27] & Above \\
Output gap, Christiano--Fitzgerald & 2000--25 & 0.57 & 0.41 & 1 of 9 & 0.17 & [0.08, 0.26] & Above \\
Output gap, Hamilton & 2000--25 & 0.43 & 0.33 & 2 of 9 & 0.10 & [$-$0.06, 0.27] & Not distinguishable \\
GDP per capita growth & 2000--25 & 0.47 & 0.35 & 2 of 9 & 0.12 & [$-$0.01, 0.19] & Not distinguishable \\
\midrule
Terms-of-trade changes & 2006--24 & 0.51 & 0.25 & 1 of 9 & 0.26 & [0.10, 0.28] & Above \\
CPI inflation & 2005--25 & 0.41 & 0.44 & 6 of 9 & $-$0.03 & [$-$0.32, 0.11] & Not distinguishable \\
Exchange-rate changes & 2005--25 & 0.32 & 0.48 & 7 of 8 & $-$0.17 & [$-$0.43, $-$0.02] & Below \\
\botrule
\end{tabular*}
\tablenote{Coherence is the mean correlation of an economy's series with the CCA members other than itself (Eq.~\ref{eq:coherence}). $D$ = Mongolia's coherence minus that of the median CCA member. Confidence intervals from a moving-block bootstrap over years (block length 3, 1,999 replications), resampling all economies jointly. ``Above'' (``Below'') = the 90\% interval lies entirely above (below) zero. Rank among Mongolia and the CCA economies with data (1 = most aligned); Turkmenistan has no exchange-rate data.}
\end{table}

\subsection{Where Does the Alignment Come From?}

Common external factors account for much of the co-movement (Table~\ref{S-tab:residual}). Under the baseline filter, removing the world output gap and world commodity prices lowers Mongolia's coherence from 0.36 to 0.20, and adding the cycles of China and Russia lowers it to 0.12. Across the six measures, the two sets of factors remove between 27\% and 67\% of Mongolia's measured coherence, 51\% on average. The same happens within the CCA, where the mean pairwise correlation falls from 0.34 to 0.16, so the region's own synchronization is also largely borrowed from the world. After their removal Mongolia is not significantly below the median member under all six measures. The residual co-movement is small, however, and with trade at well under 1\% of Mongolia's total it is unlikely to come from bilateral trade.

\begin{figure}[htbp]
\centering
\includegraphics[width=\textwidth]{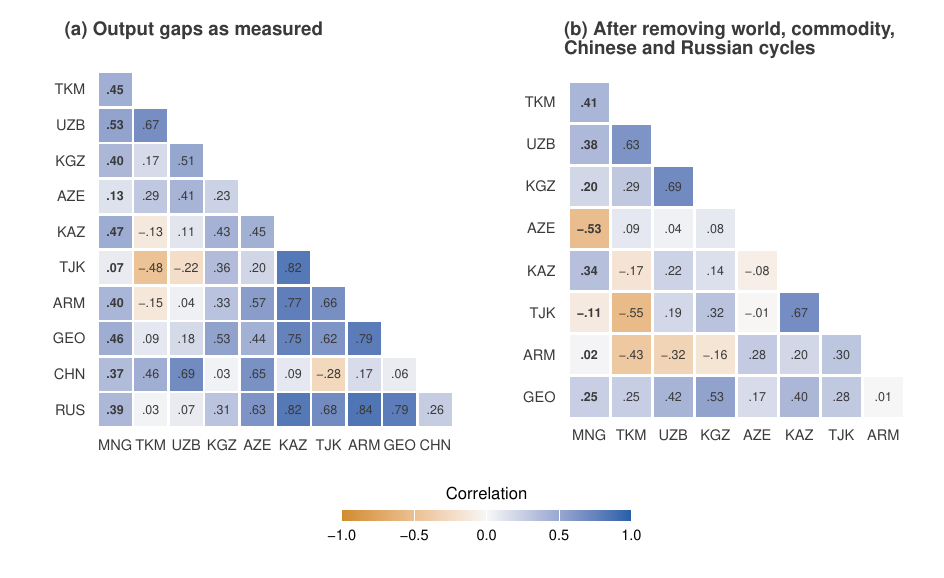}
\caption{Correlation matrices of output gaps (HP filter, $\lambda=100$), 2000--2025. (a) As measured. (b) Residuals after removing the common factors (Equation~\ref{eq:resid}). Economies ordered by average-linkage clustering of (a). Source: authors' calculations.}\label{fig:cormat}
\end{figure}

\begin{figure}[htbp]
\centering
\includegraphics[width=0.95\textwidth]{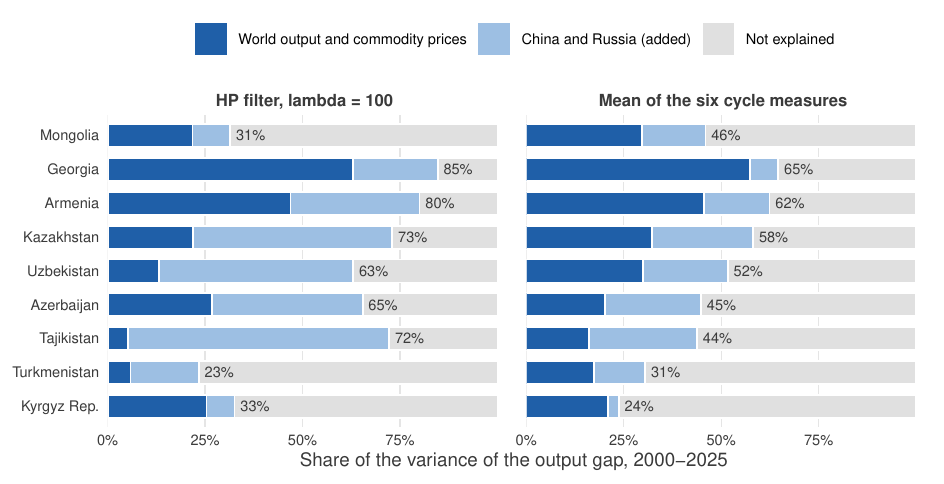}
\caption{Variance decomposition of output gaps, 2000--2025: share explained by the world output gap and real commodity prices, additional share explained by the Chinese and Russian output gaps, and remainder (sequential $R^2$ from Equation~\ref{eq:resid}). Labels give the total explained share. Source: authors' calculations.}\label{fig:vdecomp}
\end{figure}

Figure~\ref{fig:cormat} shows the structure behind these averages. As measured, Mongolia's output gap correlates positively with every economy in the sample, and clustering groups it with Turkmenistan and Uzbekistan, the region's other large exporters of gas, gold and cotton, while the Caucasus economies, Kazakhstan and Tajikistan form a second group. Once the common factors are removed, Mongolia's mean correlation with the CCA falls from 0.36 to 0.12; what remains is concentrated in Turkmenistan (0.41), Uzbekistan (0.38) and Kazakhstan (0.34), while the correlation with Azerbaijan ($-$0.53) turns negative. Figure~\ref{fig:vdecomp} decomposes the variance of each cycle. Under the HP filter the common factors explain 31\% of the variance of Mongolia's output gap, against 69\% for the median member; averaged over the six measures the shares are 46\% and 48\%. Mongolia's cycle is no more exposed to the common factors than the typical member's (under the baseline filter it is less exposed), and it has a large component of its own, visible in the 2009--2010 downturn and the mining boom (Figure~\ref{fig:gaps}).

\subsection{Prices, Exchange Rates and Institutions}

\begin{figure}[htbp]
\centering
\includegraphics[width=0.88\textwidth]{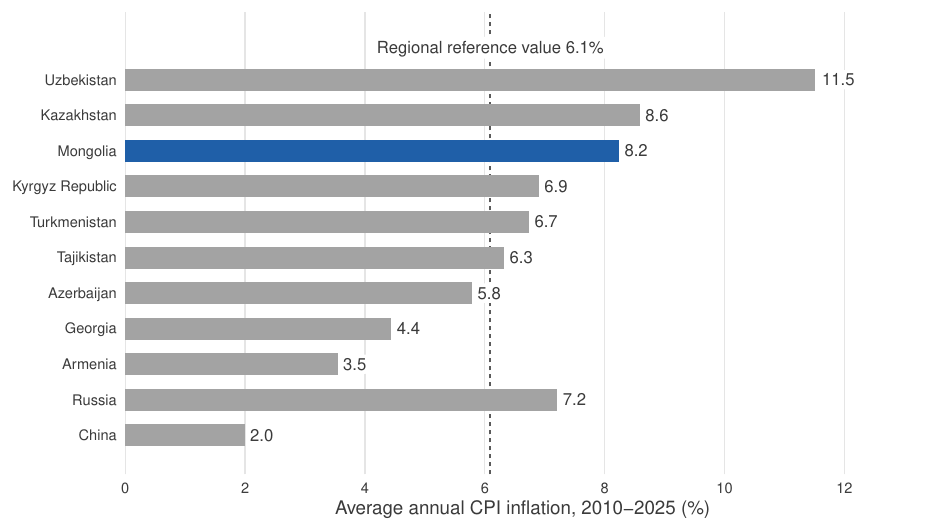}
\caption{Average annual CPI inflation, 2010--2025, against the regional reference value (mean of the three lowest rates among Mongolia and the CCA plus 1.5 percentage points). Source: IMF World Economic Outlook; authors' calculations.}\label{fig:inflation}
\end{figure}

Mongolia's inflation averaged 8.2\% over 2010--2025, against 6.5\% for the median CCA economy and a regional reference value of 6.1\%, which only Armenia, Azerbaijan and Georgia, the three economies that set it, meet (Figure~\ref{fig:inflation}; Table~\ref{S-tab:shocks}). The togrog lost 60\% of its US dollar value over 2010--2024, close to the tenge's 69\%, but it was less volatile year to year than most CCA currencies (Figure~\ref{S-fig:er}). Governance does not set Mongolia apart: in 2025 it was at or above the CCA median on all six Worldwide Governance Indicators (Table~\ref{S-tab:gov}). Logistics do: Mongolia scores 2.50 on the 2023 Logistics Performance Index against a CCA median of 2.55, and it was furthest behind the CCA on institutions, infrastructure and financial market development in the last comparable Global Competitiveness Index (Figure~\ref{S-fig:gciradar}; Table~\ref{S-tab:gci}).

\subsection{Trade Against the Gravity Norm}

Table~\ref{tab:ppml} reports the gravity estimates. Trade falls with distance (elasticity $-$1.05); pairs of former Soviet republics in the CIS area, a legacy Mongolia lacks, trade 144\% more than other pairs; and EAEU membership adds a further 111\%, although only at the 10\% significance level. In the pooled specification of column (2), the Mongolia--CCA coefficient is $-$0.08 (standard error 0.55, $p$ $=0.888$): in total, Mongolia trades with the CCA about as much as size, distance and the characteristics of each pair predict, with a ratio of the norm to actual trade of 1.08 (90\% interval 0.44--2.68). H3 is therefore rejected for total trade.

\begin{figure}[htbp]
\centering
\includegraphics[width=0.95\textwidth]{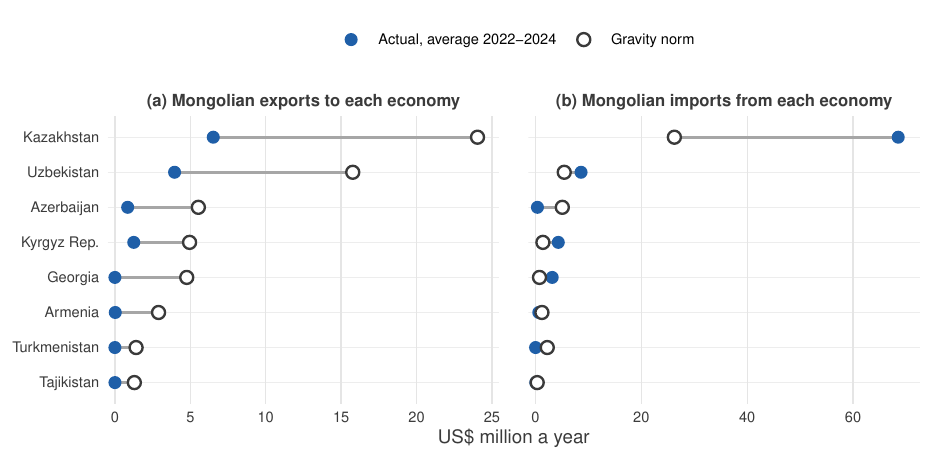}
\caption{Mongolia's trade with each CCA economy against the gravity norm (column 3 of Table~\ref{tab:ppml} with the Mongolia--CCA coefficients set to zero), average 2022--2024. Source: UN Comtrade; authors' estimates.}\label{fig:gravgap}
\end{figure}

\begin{figure}[htbp]
\centering
\includegraphics[width=0.95\textwidth]{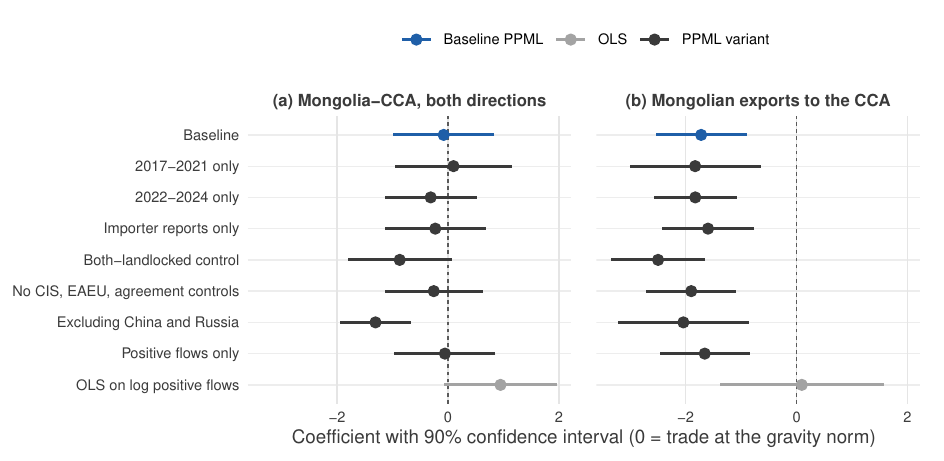}
\caption{Mongolia--CCA gravity coefficients across samples, controls and estimators, with 90\% confidence intervals (Table~\ref{S-tab:ppmlrobust}). Source: authors' estimates.}\label{fig:spec}
\end{figure}

The total hides a sharp asymmetry (column 3). Mongolia's exports to the CCA have a coefficient of $-$1.72 (standard error 0.50, $p$ $<0.001$), so that the export norm is 5.6 times actual exports (90\% interval 2.5--12.7), whereas its imports from the CCA are, if anything, above the norm (coefficient 0.66, $p$ $=0.318$). With a both-landlocked control the export shortfall widens to a coefficient of $-$2.50 (column 4). Figure~\ref{fig:gravgap} turns the estimates into amounts, partner by partner (Table~\ref{S-tab:potential}): Mongolian exports to the region averaged US\$12.6 million a year in 2022--2024 against a norm of about US\$61 million, while imports of US\$86 million exceeded their norm of US\$43 million. Exports fall short of the norm with every partner, while imports exceed it mainly because of Kazakhstan. Kazakhstan and Uzbekistan account for 66\% of the export norm. The export shortfall is robust (Table~\ref{S-tab:ppmlrobust}): across the eight PPML variants, including samples before and after the 2022 sanctions and excluding all trade with China and Russia, the export coefficient ranges from $-$2.50 to $-$1.60 and is significant at the 5\% level in every PPML variant, so that the export norm is 4.9 to 12.2 times actual exports. Only a log-linear OLS regression on positive flows, biased under heteroskedasticity \citep{SantosSilva2006}, gives an insignificant export coefficient (0.09). Figure~\ref{fig:spec} summarizes these checks. H3 is supported for Mongolian exports.\footnote{A calibrated benchmark that scales trade with China or Russia by partners' GDP and distance gives US\$249--1,302 million (Table~\ref{S-tab:gravity}), but it embeds the contiguity premium of Mongolia's two neighbors.}

\begin{table}[htbp]
\centering
\caption{Structural gravity estimates, PPML, 2017--2024}\label{tab:ppml}%
\scriptsize
\begin{tabular*}{\textwidth}{@{\extracolsep\fill}lrrrr@{}}
\toprule
 & (1) & (2) & (3) & (4) \\
\midrule
Log distance & $-$1.04$^{***}$ & $-$1.05$^{***}$ & $-$1.05$^{***}$ & $-$1.02$^{***}$ \\
 & (0.24) & (0.25) & (0.25) & (0.25) \\
Contiguity & $-$0.02 & $-$0.02 & $-$0.02 & $-$0.07 \\
 & (0.30) & (0.30) & (0.30) & (0.30) \\
Common official language & 0.12 & 0.11 & 0.11 & 0.12 \\
 & (0.35) & (0.36) & (0.36) & (0.37) \\
Colonial relationship & 0.48$^{*}$ & 0.50$^{*}$ & 0.50$^{*}$ & 0.75$^{***}$ \\
 & (0.27) & (0.30) & (0.30) & (0.26) \\
Both former Soviet (CIS area) & 0.90$^{***}$ & 0.89$^{**}$ & 0.89$^{**}$ & 0.62$^{**}$ \\
 & (0.33) & (0.37) & (0.37) & (0.31) \\
Both EAEU members & 0.74$^{*}$ & 0.74$^{*}$ & 0.75$^{*}$ & 0.82$^{**}$ \\
 & (0.42) & (0.42) & (0.42) & (0.41) \\
Other trade agreement & $-$0.26 & $-$0.26 & $-$0.26 & $-$0.22 \\
 & (0.30) & (0.30) & (0.30) & (0.29) \\
Both landlocked &  &  &  & 0.93$^{***}$ \\
 &  &  &  & (0.25) \\
Mongolia--CCA & $-$0.40 & $-$0.08 &  &  \\
 & (0.46) & (0.55) &  &  \\
\quad Mongolian exports to CCA &  &  & $-$1.72$^{***}$ & $-$2.50$^{***}$ \\
 &  &  & (0.50) & (0.52) \\
\quad Mongolian imports from CCA &  &  & 0.66 & $-$0.16 \\
 &  &  & (0.66) & (0.68) \\
Mongolia--China &  & 0.30 & 0.30 & 0.12 \\
 &  & (0.60) & (0.60) & (0.58) \\
Mongolia--Russia &  & 2.64$^{***}$ & 2.64$^{***}$ & 2.70$^{***}$ \\
 &  & (0.33) & (0.33) & (0.32) \\
\midrule
Exporter-year and importer-year fixed effects & Yes & Yes & Yes & Yes \\
Observations & 35,245 & 35,245 & 35,245 & 35,245 \\
Pseudo-$R^2$ & 0.988 & 0.988 & 0.988 & 0.988 \\
\botrule
\end{tabular*}
\tablenote{Dependent variable: bilateral goods exports (US\$ million), zeros included; sample as described in the text. Standard errors clustered by country pair in parentheses; $^{*}$ $p<0.1$, $^{**}$ $p<0.05$, $^{***}$ $p<0.01$. The Mongolia--CCA dummy covers trade in either direction; columns (3) and (4) split it by direction. Both landlocked = neither partner has a sea coast \citep{MayerZignago2011}.}
\end{table}

\subsection{How Far Can the Interim Agreement Go?}\label{sec:simulation}

\begin{figure}[htbp]
\centering
\includegraphics[width=0.95\textwidth]{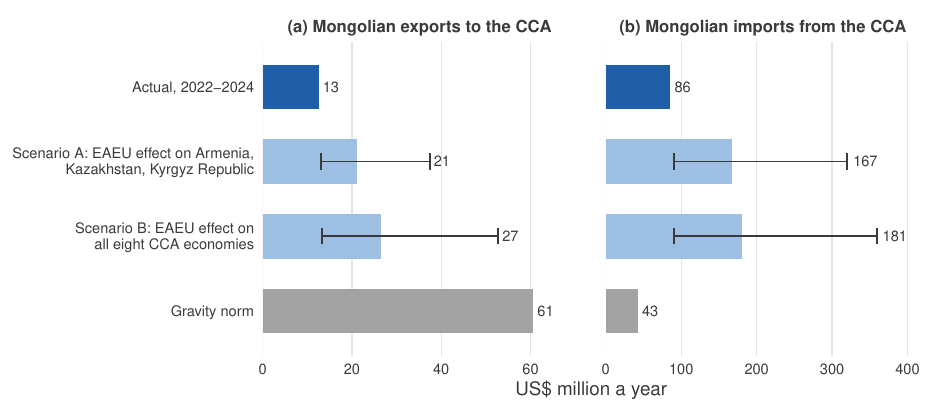}
\caption{Ex ante simulation of an agreement effect equal to the estimated EAEU coefficient (Equation~\ref{eq:sim}), applied to average 2022--2024 flows, with 90\% confidence intervals; the gravity norm is shown for comparison. Source: authors' estimates.}\label{fig:simulation}
\end{figure}

The interim agreement with the EAEU took effect after the sample ends, but Equation~\ref{eq:sim} bounds what it can achieve. Pairs of EAEU members trade 111\% more than comparable pairs (coefficient 0.75, $p$ $=0.075$), whereas the average other trade agreement in the sample has no measurable effect (coefficient $-$0.26, $p$ $=0.384$). Mongolia exports US\$7.8 million a year to Armenia, Kazakhstan and the Kyrgyz Republic, the CCA members of the EAEU. Applied to these flows, the EAEU effect would add US\$8.6 million a year (90\% interval 0.5--24.9). That is about 18\% of the US\$48 million gap between Mongolia's exports to the CCA and the gravity norm (Figure~\ref{fig:simulation}; Table~\ref{S-tab:simulation}). That the share is small does not depend on the specification. Across the seven PPML variants of Table~\ref{S-tab:ppmlrobust} the EAEU coefficient ranges from 0.12 to 0.82, and the share of the gap closed from 2\% to 21\%. Even an effect as large as the baseline on exports to all eight CCA economies would close about 29\% of the gap (upper 90\% bound 84\%). Because Mongolia already imports far more from the region than it exports to it, the same effect would raise imports from the three EAEU members by US\$81 million, 9 times the export gain. Preferences scale up existing flows; they cannot create exports of goods the region does not buy.

\subsection{Product Structure: Why Mongolia Sells Little to the Region}

\begin{figure}[htbp]
\centering
\includegraphics[width=0.88\textwidth]{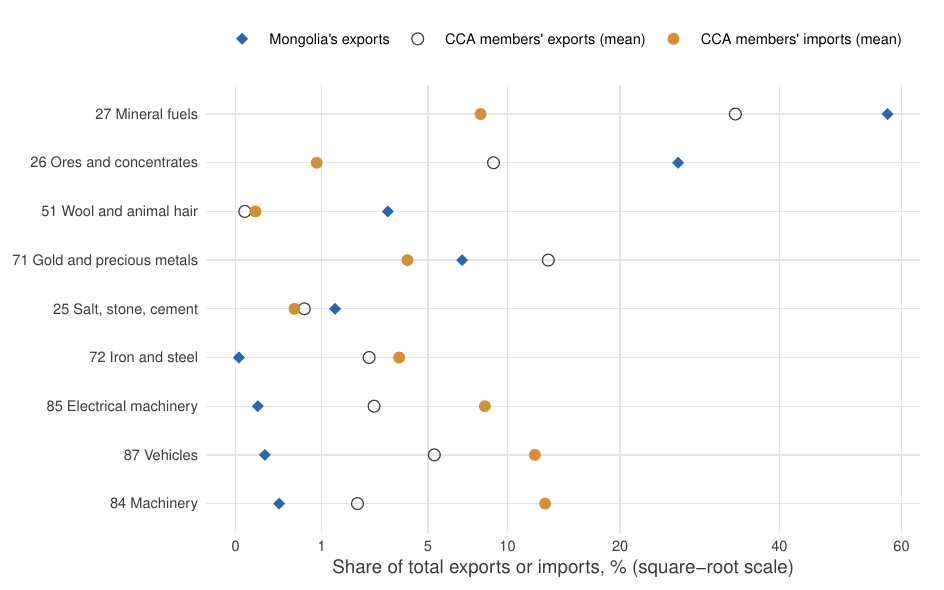}
\caption{Product profile of trade: shares of the main HS 2-digit chapters in Mongolia's exports and in the CCA members' exports and imports (simple means across members), 2022--2024. Source: UN Comtrade; authors' calculations.}\label{fig:products}
\end{figure}

\begin{figure}[htbp]
\centering
\includegraphics[width=0.66\textwidth]{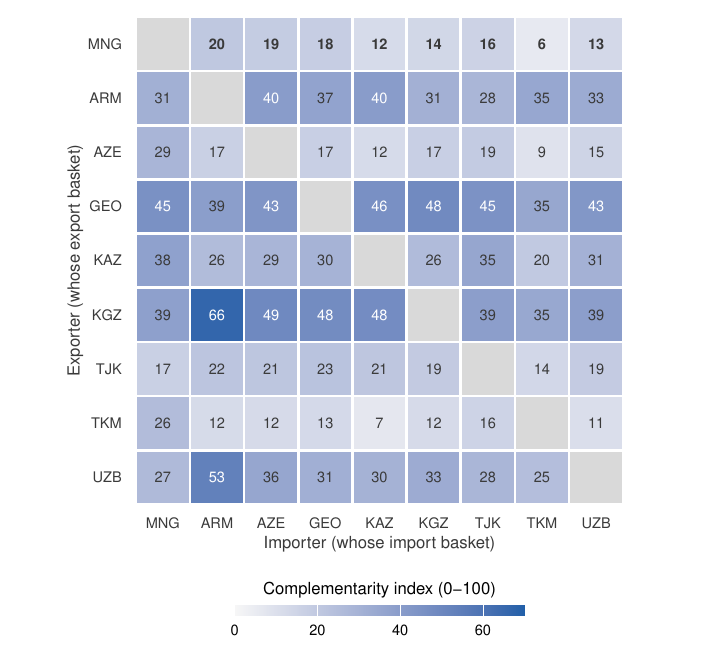}
\caption{Bilateral trade complementarity (Equation~\ref{eq:tci}): match between the row economy's exports and the column economy's imports, HS 2-digit chapters, 2022--2024 (0 = no overlap, 100 = identical baskets). Source: UN Comtrade; authors' calculations.}\label{fig:tciheat}
\end{figure}

The product data explain the asymmetry (Figures~\ref{fig:products} and~\ref{fig:tciheat}; Table~\ref{S-tab:compl}). In 2022--2024 Mongolia's three largest export chapters were mineral fuels (HS 27, 57\%), ores and concentrates (HS 26, 26\%) and gold and precious metals (HS 71, 7\%), together 91\% of exports against 63\% for the median CCA member, and its export concentration (Herfindahl index 0.41 against 0.19) is among the highest in the group. The CCA economies produce these goods rather than import them. Mongolia's export complementarity with members' imports is 14.7, against a median of 30.8 and a member range of 11.8--46.3; only Turkmenistan's exports match the other members' import demand less well (11.8). H4 is supported. The same exports match China's import demand far better (37.7), which is where they go. By contrast, the members' exports match Mongolia's import demand (31.3) about as well as they match one another's (28.7), which is why Mongolian imports from the region reach the gravity norm. Mongolia's export basket is also the most similar to theirs (similarity 38.8 against a median of 31.1). Because HS 2-digit chapters group distinct products (coal and refined petroleum both fall in chapter 27), these indices, if anything, overstate the true match between Mongolia's exports and CCA demand.

\begin{figure}[htbp]
\centering
\includegraphics[width=0.88\textwidth]{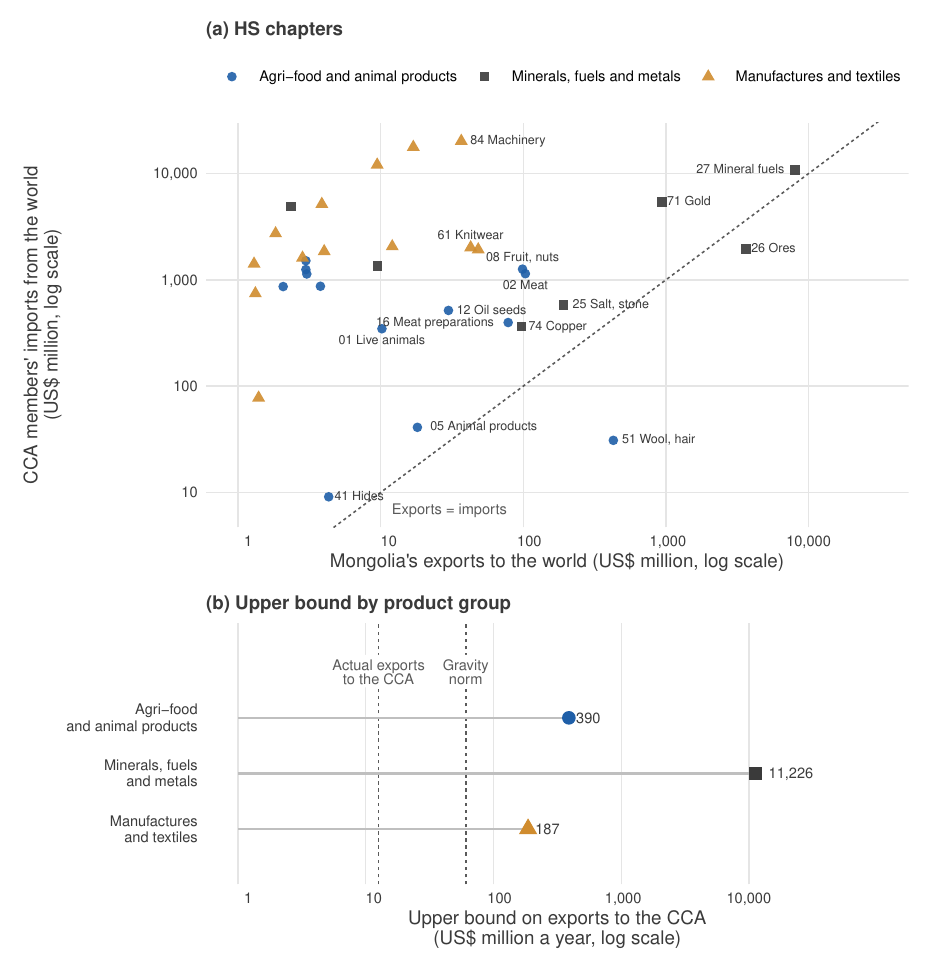}
\caption{Product-level upper bound on Mongolia's exports to the CCA, average 2022--2024. (a) Mongolia's exports and the CCA economies' imports by HS chapter, both with the world. (b) Sum over chapters of the smaller of the two, by product group, against actual exports to the CCA and the gravity norm. Source: UN Comtrade; authors' calculations.}\label{fig:bound}
\end{figure}

The product-level bound shows where the limit lies (Figure~\ref{fig:bound}; Table~\ref{S-tab:bound}). For minerals the bound of US\$11,226 million is an artifact of broad chapters: chapter 27 pairs Mongolia's coal with the refined fuels the region buys, and the members themselves produce ores and gold. Outside minerals the picture differs. The bound is US\$576 million a year, 46 times Mongolia's current exports to the region, and US\$390 million of it is in agri-food and animal products, led by meat (US\$103 million), fruit and nuts (US\$99 million) and meat preparations (US\$78 million). In most of these products regional demand exceeds what Mongolia now sells anywhere, so the binding constraints are trade costs, standards and supply capacity rather than demand.

\subsection{Beyond Mongolia: The Proposition Across the Region}\label{sec:crosspair}

\begin{figure}[htbp]
\centering
\includegraphics[width=\textwidth]{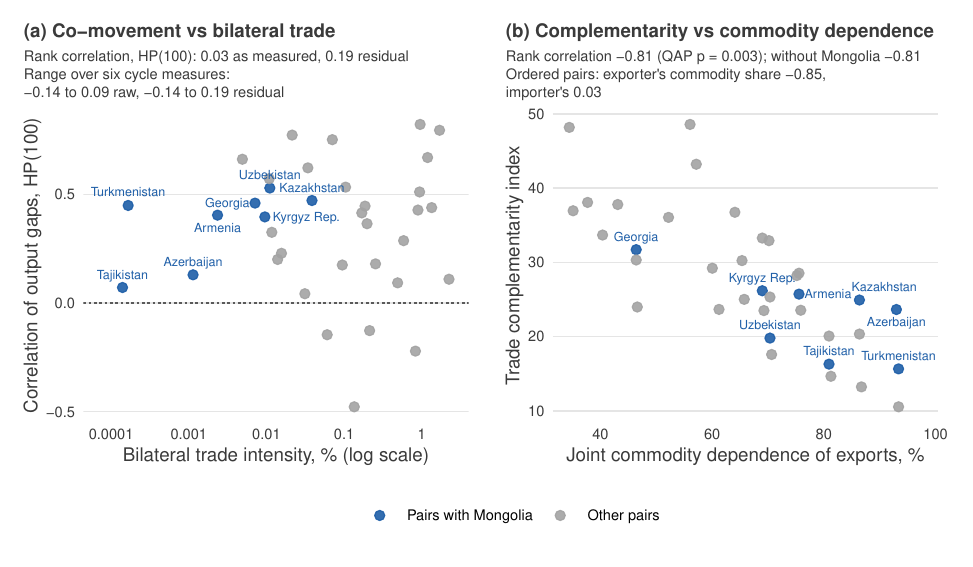}
\caption{Cross-pair evidence, 36 pairs of the nine economies: (a) output-gap correlation (HP filter, $\lambda=100$), 2000--2025, against bilateral trade intensity, 2017--2024; (b) trade complementarity against joint commodity dependence of exports, 2022--2024. Source: authors' calculations.}\label{fig:crosspair}
\end{figure}

Is the pattern peculiar to Mongolia? Across the 36 pairs of the nine economies, co-movement is unrelated to bilateral trade (Figure~\ref{fig:crosspair}a; Table~\ref{S-tab:crosspair}). Its rank correlation with trade intensity ranges from $-$0.14 to 0.09 across the six cycle measures, and from $-$0.14 to 0.19 after common factors are removed, with no QAP $p$-value below 0.32. Regional trade is probably too small to synchronize cycles: the median pair conducts 0.08\% of its total trade with each other. Complementarity, in contrast, falls steeply with commodity dependence (rank correlation $-$0.81, $p$ = 0.003; $-$0.81 without Mongolia). It is the exporter's commodity share that matters, not the importer's (Figure~\ref{fig:crosspair}b): commodity exporters' baskets match regional import demand poorly. Removing the common factors lowers every economy's coherence, by 0.14 to 0.29, but the size of the fall is not significantly related to commodity dependence ($p$ = 0.27). Alignment without integration is therefore a feature of the whole region, not of Mongolia alone.

\subsection{Summary}\label{sec:summary}

Table~\ref{tab:scorecard} maps the evidence onto the conditions of Table~\ref{tab:conditions}. H1 is supported for business cycles, external shocks and governance, and rejected for income growth, the level of inflation, exchange-rate co-movement and logistics; H2 is supported; H3 is rejected for total trade but supported for exports; and H4 is supported.

\begin{table}[htbp]
\centering
\caption{Regional benchmark scorecard: Mongolia against the median CCA member}\label{tab:scorecard}%
\footnotesize
\begin{tabular}{@{}>{\raggedright\arraybackslash}p{2.6cm}>{\raggedright\arraybackslash}p{4.5cm}>{\raggedright\arraybackslash}p{3.5cm}>{\raggedright\arraybackslash}p{1.9cm}@{}}
\toprule
Criterion & Mongolia & Median CCA member & Verdict \\
\midrule
Income convergence (C6) & Growth 4.6\% a year, 2000--2025; 88\% of CCA median income in 2025 (121\% in 2000) & Growth 5.4\% a year & Not met \\
Business cycles (C7) & Not significantly below the median member under 6 of 6 cycle measures; significantly above it under 2 & Within-CCA coherence (Table~\ref{tab:coherence}) & Met \\
Shock symmetry (C7) & Terms-of-trade coherence 0.51 & Coherence 0.25 & Met \\
Inflation (C8) & Mean 8.2\%, 2010--2025; co-movement 0.41 & Mean 6.5\%; co-movement 0.44 & Partly met \\
Exchange rate (C8) & Volatility 5.9; co-movement 0.32 & Volatility 8.3; co-movement 0.48 & Partly met \\
Governance (C6) & At or above the CCA median on 6 of 6 governance dimensions & CCA median & Met \\
Logistics (C2) & At or above the CCA median on 1 of 7 logistics components & CCA median & Not met \\
Regional trade (C4) & CCA share of Mongolia's trade: 0.4\%; exports to the CCA about 1/6 of the gravity norm, imports at or above it & Share of trade with other members: 10.5\% & Not met \\
Trade complementarity (C1) & Export complementarity with members' imports 14.7 (rank 8 of 9) & 30.8 & Not met \\
\botrule
\end{tabular}
\tablenote{Met: at least as favorable as the median CCA member; for business cycles, coherence not significantly below the median (Table~\ref{tab:coherence}). Exchange-rate volatility: standard deviation of annual changes against the US dollar, 2011--2025. Complementarity: Table~\ref{S-tab:compl}. Two-part criteria are partly met when one part is satisfied.}
\end{table}

\section{Discussion}\label{sec:discussion}

\subsection{Common Exposure Breeds Co-movement, Not Trade}

The central finding is that Mongolia is aligned with the CCA without being integrated with it, and that both facts have the same source, as the Proposition predicts. Exposure to world prices of fuels and metals moves Mongolia's cycle with the region's, and the specialization behind that exposure leaves the region little to buy from Mongolia. What the economies share is exposure to the same price cycle rather than the same products: Mongolia exports coal, copper and gold, Kazakhstan and Azerbaijan oil. This is the specialization mechanism of \citet{Kenen1969} and \citet{Krugman1993} seen from the data, and it explains why the endogeneity argument of \citet{FrankelRose1998} cannot be relied on here. In the case that made that argument persuasive, the Central and Eastern European candidates for the euro area, convergence was driven by intra-industry trade with the existing members \citep{Fidrmuc2004}; Mongolia and the CCA have neither the trade nor the intra-industry structure.

The findings also qualify the common reading of trade gaps. An aggregate gravity estimate would suggest that Mongolia already trades with the region at its norm, but the directional estimates show a large export gap behind it. For small commodity exporters such a gap is often a product-mix problem rather than a trade-cost problem, and tariff preferences cannot change what the region needs to import \citep{Michaely1996,Wani2024}. The divergence in income is more worrying than that in prices. Trade-led convergence needs trade, and the record of resource-dependent economies points to macroeconomic management, public investment and backward linkages as binding constraints \citep{vanderPloeg2011,SavonaBontadini2023}.

\subsection{Comparison with Previous Evidence}

The results agree with earlier findings in most respects, with one instructive exception. That about half of the co-movement is due to common factors is consistent with evidence that a world factor and commodity prices drive a large part of output fluctuations in commodity exporters \citep{Kose2003,FernandezEtAl2017,DrechselTenreyro2018}. The exception is trade: in broad samples bilateral trade is the most robust determinant of co-movement \citep{FrankelRose1998,BaxterKouparitsas2005}, but across the region's 36 pairs it is unrelated to co-movement. Where trade is negligible, co-movement must come from other channels, chiefly shared exposure to world prices and large partners, which is why readiness tests built on synchronization need the residual check proposed here. The export shortfall agrees with the finding that regional agreements raised the trade of Kazakhstan and Uzbekistan within CAREC but not Mongolia's \citep{MasoodAhmed2023}. It is larger, however, than the gap estimated for Central and South Asia as a whole, where potential trade is about twice actual trade \citep{Wani2024}; for Mongolia's exports the norm is about 5.6 times actual trade. The EAEU coefficient, close to a doubling of trade, is in line with the average effect of trade agreements \citep{BaierBergstrand2007} and with the higher exports of EAEU members among Asian landlocked developing countries \citep{Sodnomdavaa2026}. It exceeds the mixed ex post effects of the EAEU on its members' trade \citep{Cerqua2024}, which supports reading the simulation as an upper bound. The togrog's weak co-movement with regional currencies reflects a gradual float rather than step devaluations, an advantage for a commodity exporter facing its own shocks \citep{Broda2004,CespedesVelasco2012}.

\subsection{Where the Economic Value Lies}

Five channels carry real value, and none depends on deep institutional integration.

\begin{enumerate}
\item \textbf{Transit and corridors.} Every shipment between Mongolia and the CCA crosses Russia or China. Corridors raise trade when border procedures and logistics improve with them \citep{deSoyres2020,AlamBlancas2026}, and they would lower Mongolia's costs with all partners.
\item \textbf{Agri-food exports.} Mongolia's exports to the CCA are livestock products, where diversification studies locate its comparative advantage \citep{Dagys2025,GylfasonNganou2025}. Regional demand for them is large relative to Mongolian supply (Figure~\ref{fig:bound}). Mutual recognition of sanitary and phytosanitary (SPS) standards with Kazakhstan and Uzbekistan would let meat and meat preparations reach the region \citep{SanteramoLamonaca2022}.
\item \textbf{Import diversification.} China and Russia supply 64\% of Mongolia's imports, and imports from Russia, mostly fuel, are far above the gravity norm (coefficient 2.64). Widening the CCA channel for fuel, grain and food would reduce supply risk.
\item \textbf{Behind-the-border reform.} Non-tariff barriers bind trade in the region \citep{IMF2025}, and deep commitments on them raise trade more than tariff cuts \citep{Dhingra2023}; single windows and risk-based inspection pay off even if trade with the CCA stays small.
\item \textbf{Strategic diversification.} Closer CCA ties give substance to the ``third neighbor'' policy. Non-aligned economies can gain in a fragmenting world \citep{Fajgelbaum2024,Baur2025}, provided they avoid becoming conduits for sanctioned trade \citep{Chupilkin2026,ItskhokiRibakova2024}.
\end{enumerate}

\subsection{Why Deeper Institutional Integration Does Not Fit}

Four obstacles stand in the way of a customs or monetary union. \emph{Economic}: the regional benchmark is itself weak. CCA output gaps correlate only 0.34 on average, most members miss the inflation reference value, and most co-movement is borrowed from world shocks. A fall in coal or metal prices would hit the whole region at once, so pooling monetary policy would offer no insurance, and a common currency would remove Mongolia's main shock absorber \citep{EdwardsLevyYeyati2005,AlSadiq2021}. \emph{Geographic}: Mongolia shares no border with any CCA economy, so a customs union excluding Russia and China would depend on their transit rules \citep{Faye2004,TakeleTveter2025}. \emph{Legal}: Kazakhstan, the Kyrgyz Republic and Armenia cannot form another customs union, and joining the EAEU would mean a common external tariff designed around Russian industry, with risks of diversion away from China \citep{Isakova2016,Tarr2016}. \emph{Political}: Kazakhstan's GDP is about 12 times Mongolia's, heterogeneity limits the efficient size of a union \citep{AlesinaAngeloni2005}, and public support for the EAEU has declined among its members \citep{Arynov2026}.

\subsection{Options and Sequencing}

\begin{figure}[htbp]
\centering
\includegraphics[width=\textwidth]{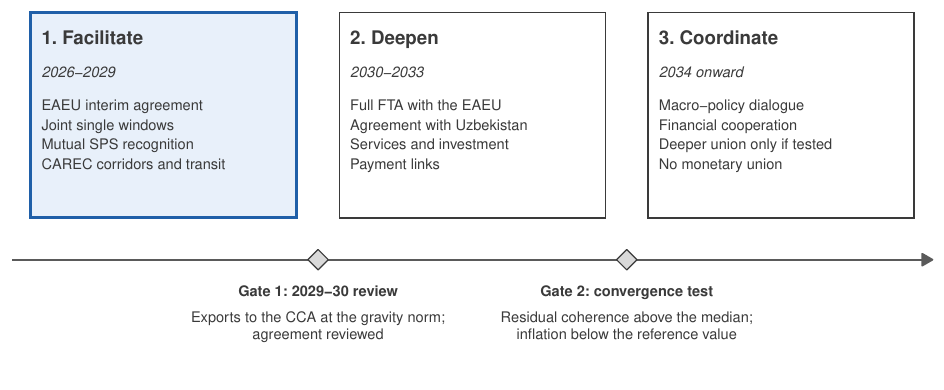}
\caption{Proposed phased path for Mongolia--CCA integration. Phases advance only when the review gate is passed; the thresholds are proposals by the authors.}\label{fig:roadmap}
\end{figure}

The options follow the principle of subsidiarity: act regionally where spillovers and scale economies are large, as with corridors and standards, and keep monetary and fiscal policy national while shocks differ \citep{AlesinaAngeloni2005}. A variable-geometry approach lets Mongolia join specific CCA projects without joining a bloc (Table~\ref{S-tab:options}). Figure~\ref{fig:roadmap} sets out a phased path whose review gates turn this article's tests into a monitoring framework. Gate 1, at the 2029--2030 review of the interim agreement, asks whether exports to the CCA have reached the gravity norm of about US\$61 million a year. The simulation suggests that tariff preferences alone will not pass it; agri-food exports are the most plausible route. Gate 2 asks whether trade has begun to change the macroeconomic picture, with inflation down from 8.2\% to below the reference value of 6.1\%. Because the tests use public data, they can be repeated at each gate.

\subsection{Lessons Beyond Mongolia}

Three lessons extend to other small economies on the margins of blocs. Measured synchronization is a weak guide to integration among commodity exporters, because common shocks synchronize their cycles whether or not they trade, as the cross-pair evidence shows for the whole region; residual coherence shows where co-movement comes from. The group a candidate would join, assessed with inference suited to short samples, is a better yardstick than an external union. And aggregate gravity estimates can hide offsetting gaps by direction, which product data reveal as costs that policy can lower or a product mix that preferences cannot change.

\section{Conclusion}\label{sec:conclusion}

Mongolia is aligned with the Caucasus and Central Asia but not integrated with it. Its business cycle moves with the region largely because all of them face the same world prices and large neighbors. The same specialization leaves its exports at about one-sixth of their gravity norm, a gap that tariff preferences can close only in small part. Across all 36 pairs of the nine economies, co-movement is unrelated to bilateral trade and complementarity falls with commodity dependence, so for commodity exporters synchronization alone is a poor test of readiness to integrate. The evidence supports functional integration (trade facilitation, corridors, standards and a free trade agreement with the EAEU) and not a customs or monetary union.

For Mongolia, the practical priorities are to monitor exports against the gravity norm before the 2029--2030 review, to pursue mutual SPS recognition with Kazakhstan and Uzbekistan, to invest in CAREC and Middle Corridor links, and to keep the exchange rate flexible. Diversification into processed and agri-food exports would do more for regional trade than any tariff preference, because it would give the region something to buy.

The analysis has limits. With nine economies and at most 26 annual observations, the tests have limited power, and a verdict of ``not distinguishable'' is an absence of evidence, not evidence of equality. The gravity coefficients are conditional associations rather than causal effects, and the simulation is a partial-equilibrium scenario. Values for 2025 are partly estimates, the terms-of-trade measure is reduced-form, the Global Competitiveness Index ends in 2017--18, and the gravity model does not capture transit costs through third countries. Complementarity at the HS 2-digit level overstates the true product match. The cross-pair tests rest on 36 pairs from one region, so their lessons for other small economies are hypotheses to be tested elsewhere. Future research could separate world, regional and country components of the cycles with dynamic factor models on quarterly data, measure complementarity at the HS 6-digit level, and evaluate the 2026 interim agreement ex post with staggered difference-in-differences gravity estimators \citep{NagengastYotov2025}.

\begin{singlespace}
\small
\section*{Acknowledgments}
The authors thank the University of Finance and Economics for financial support. The views expressed are those of the authors and do not necessarily reflect those of the University of Finance and Economics. During the preparation of this manuscript, the authors used Claude (Anthropic) for writing code, locating public data sources, and drafting and editing the text. All AI-assisted content was critically reviewed and verified by the authors, who take full responsibility for the content of the article.

\section*{Author Contributions}
Tumendelger Lkhagvasuren: conceptualization, methodology, data curation, formal analysis, software, visualization, and writing (original draft, review and editing). Khorloo Yundendorj: conceptualization and supervision. Both authors read and approved the final manuscript.

\section*{Statements and Declarations}

\subsection*{Ethical considerations}
Ethical approval was not required. The study uses only publicly available, aggregate country-level macroeconomic and trade data and involves no human participants, human data or human tissue.

\subsection*{Consent to participate}
Not applicable.

\subsection*{Consent for publication}
Not applicable.

\subsection*{Declaration of conflicting interest}
The authors declared no potential conflicts of interest with respect to the research, authorship, and/or publication of this article.

\subsection*{Funding statement}
The authors disclosed receipt of the following financial support for the research, authorship, and/or publication of this article: this work was supported by the University of Finance and Economics, Ulaanbaatar, Mongolia (grant number 0004).

\subsection*{Data availability}
All data are from public sources: the IMF World Economic Outlook and primary commodity price series, the World Bank World Development Indicators, Worldwide Governance Indicators and Logistics Performance Index, UN Comtrade, the CEPII GeoDist database and FRED. An Excel workbook with every dataset used, an Excel workbook with every result, and the R scripts that reproduce every number, table and figure are available from the corresponding author upon request; the tables and figures behind every result are in the appendix.

\end{singlespace}

\begin{singlespace}
\printbibliography
\end{singlespace}

\clearpage
\appendix
\setcounter{table}{0}\setcounter{figure}{0}
\renewcommand{\thetable}{S\arabic{table}}\renewcommand{\thefigure}{S\arabic{figure}}
\renewcommand{\theHtable}{S\arabic{table}}\renewcommand{\theHfigure}{S\arabic{figure}}
\begin{center}{\Large\bfseries Appendix: Supplemental Material\par}\end{center}
\begin{singlespace}

\noindent This appendix reproduces the Supplemental Material. It reports the tables referred to in the main text, a robustness figure and three descriptive figures on prices, exchange rates and competitiveness. All series are from the public sources listed in Table~\ref{S-tab:data}. The replication files, available from the corresponding author---an Excel workbook with every dataset, an Excel workbook with every result, and the R scripts---reproduce every number, table and figure.

\section*{S1. Supplementary Tables}

\begin{table}[htbp]
\centering
\caption{Data and sources}\label{S-tab:data}%
\footnotesize
\begin{tabular}{@{}>{\raggedright\arraybackslash}p{4.1cm}>{\raggedright\arraybackslash}p{4.1cm}>{\raggedright\arraybackslash}p{1.9cm}>{\raggedright\arraybackslash}p{2.9cm}@{}}
\toprule
Indicator & Source & Coverage & Use \\
\midrule
GDP per capita, PPP international \$ & IMF World Economic Outlook & 1992--2025 & Income convergence \\
Real GDP per capita, constant US\$ & World Bank WDI (NY.GDP.PCAP.KD) & 1990--2025 & Business cycles \\
Net barter terms of trade (2015 = 100) & World Bank WDI (TT.PRI.MRCH.XD.WD) & 2005--2024 & Shock symmetry \\
Consumer price index & IMF World Economic Outlook & 1992--2025 & Inflation \\
Exchange rate, US\$ per local currency & IMF exchange rate statistics & 1992--2025 & Exchange rates \\
World real GDP per capita; IMF commodity price index; US CPI & World Bank WDI; IMF via FRED & 1992--2025 & Residual coherence \\
Worldwide Governance Indicators & World Bank & 1996--2025 & Governance \\
Logistics Performance Index & World Bank & 2007--2022 & Logistics \\
Bilateral goods trade & UN Comtrade & 2017--2024 & Gravity model \\
Goods trade with the world by HS 2-digit chapter & UN Comtrade (partner mirror data for Turkmenistan) & 2022--2024 & Complementarity \\
Distance, contiguity, language, colonial ties, landlocked status & CEPII GeoDist & Time-invariant & Gravity model \\
Regional trade agreements & Coded by the authors (Table~\ref{S-tab:rta}) & 2017--2024 & Gravity model \\
\botrule
\end{tabular}
\tablenote{Macroeconomic series were retrieved from the IMF and World Bank databases in November 2026; values for 2025 are partly estimates. Coverage refers to the longest span available for the nine economies.}
\end{table}

\begin{table}[htbp]
\centering
\caption{Mongolia and the CCA economies: income, export base and memberships}\label{S-tab:structure}%
\footnotesize
\begin{tabular*}{\textwidth}{@{\extracolsep\fill}lr>{\raggedright\arraybackslash}p{3.2cm}lll@{}}
\toprule
Economy & GDP p.c. & Main exports & EAEU & WTO & CAREC \\
\midrule
Kazakhstan & 37,851 & Oil, metals & Member & Member & Member \\
Georgia & 25,136 & Re-exported vehicles, ferroalloys, copper ore & -- & Member & Member \\
Azerbaijan & 22,314 & Oil, gas & -- & Acceding & Member \\
Armenia & 21,153 & Copper ore, gold & Member & Member & -- \\
Turkmenistan & 19,314 & Natural gas & -- & Acceding & Member \\
\textbf{Mongolia} & 17,773 & Coal, copper concentrate, gold & Interim agreement & Member & Member \\
Uzbekistan & 11,623 & Gold, gas, cotton and textiles & -- & Acceding & Member \\
Kyrgyz Rep. & 7,878 & Gold & Member & Member & Member \\
Tajikistan & 5,062 & Aluminum, gold, cotton & -- & Member & Member \\
\botrule
\end{tabular*}
\tablenote{GDP p.c. = GDP per capita in 2025, PPP international dollars \citep{IMFWEO2026}. Export descriptions from \citet{IMF2018} and \citet{WTO2025}. Turkmenistan's WTO accession working party was established in 2022. EAEU = Eurasian Economic Union; CAREC = Central Asia Regional Economic Cooperation program.}
\end{table}

\begin{table}[htbp]
\centering
\caption{Mongolia's goods trade with the CCA economies, average 2022--2024 (US\$ million)}\label{S-tab:trade}%
\footnotesize
\begin{tabular*}{\textwidth}{@{\extracolsep\fill}lrrrr@{}}
\toprule
Partner & Exports & Imports & Total & Share of total (\%) \\
\midrule
Kazakhstan & 6.5 & 68.5 & 75.1 & 0.34 \\
Uzbekistan & 4.0 & 8.6 & 12.6 & 0.06 \\
Kyrgyz Rep. & 1.2 & 4.3 & 5.6 & 0.03 \\
Georgia & 0.0 & 3.2 & 3.2 & 0.01 \\
Azerbaijan & 0.8 & 0.4 & 1.2 & 0.01 \\
Armenia & 0.0 & 0.6 & 0.7 & 0.00 \\
Tajikistan & 0.0 & 0.1 & 0.1 & 0.00 \\
Turkmenistan & 0.0 & 0.0 & 0.0 & 0.00 \\
\midrule
\textbf{CCA total} & 12.6 & 85.7 & 98.3 & 0.44 \\
Memo: median CCA member$^{a}$ &  &  &  & 10.53 \\
\midrule
Memo: China & 12,063 & 3,772 & 15,835 & 71.33 \\
Memo: Russia & 74 & 1,680 & 1,754 & 7.90 \\
Memo: world & 13,390 & 8,810 & 22,199 & 100.00 \\
\botrule
\end{tabular*}
\tablenote{UN Comtrade \citep{Comtrade2026}. Each flow is taken from the importer's report where available and from the exporter's report otherwise; Mongolia's totals sum its bilateral flows on the same basis. $^{a}$Median, over the eight CCA economies, of the share of each economy's goods trade conducted with the other seven.}
\end{table}

\begin{table}[htbp]
\centering
\caption{Correlation of Mongolia's output gap with partners, 2000--2025, under six cycle measures}\label{S-tab:bcs}%
\footnotesize
\begin{tabular*}{\textwidth}{@{\extracolsep\fill}lrcrrrrr@{}}
\toprule
Partner & HP(100) & 95\% CI & HP(6.25) & BK & CF & Hamilton & $\Delta\ln y$ \\
\midrule
Armenia & 0.40 & [0.02, 0.68] & 0.78 & 0.76 & 0.81 & 0.68 & 0.58 \\
Azerbaijan & 0.13 & [$-$0.27, 0.49] & 0.12 & 0.17 & 0.19 & 0.15 & 0.22 \\
Georgia & 0.46 & [0.09, 0.72] & 0.71 & 0.72 & 0.69 & 0.56 & 0.62 \\
Kazakhstan & 0.47 & [0.10, 0.73] & 0.72 & 0.70 & 0.81 & 0.41 & 0.45 \\
Kyrgyz Rep. & 0.40 & [0.01, 0.68] & 0.42 & 0.49 & 0.57 & 0.44 & 0.43 \\
Tajikistan & 0.07 & [$-$0.33, 0.45] & 0.44 & 0.59 & 0.71 & 0.20 & 0.33 \\
Turkmenistan & 0.45 & [0.07, 0.71] & 0.29 & 0.40 & 0.41 & 0.48 & 0.56 \\
Uzbekistan & 0.53 & [0.18, 0.76] & 0.23 & 0.37 & 0.41 & 0.47 & 0.55 \\
Mean, CCA partners & 0.36 &  & 0.46 & 0.53 & 0.57 & 0.43 & 0.47 \\
\midrule
China & 0.37 & [$-$0.02, 0.66] & 0.29 & 0.36 & 0.16 & 0.40 & 0.43 \\
Russia & 0.39 & [0.00, 0.67] & 0.69 & 0.70 & 0.75 & 0.45 & 0.46 \\
\midrule
\multicolumn{8}{@{}l}{\textit{Memo: mean pairwise correlation}}\\
Within CCA (28 pairs) & 0.34 &  & 0.37 & 0.38 & 0.35 & 0.32 & 0.35 \\
\botrule
\end{tabular*}
\tablenote{Cycles are computed on log real GDP per capita. HP = Hodrick--Prescott filter with the smoothing parameter in parentheses; BK = Baxter--King band-pass filter (2--8 years, $K=3$; effective sample 2000--2022); CF = Christiano--Fitzgerald asymmetric filter (2--8 years); Hamilton = regression filter with $h=2$, $p=2$; $\Delta\ln y$ = annual growth rate. Confidence intervals use the Fisher $z$-transformation.}
\end{table}

\begin{table}[htbp]
\centering
\caption{Robustness of the coherence test}\label{S-tab:cohrobust}%
\scriptsize
\begin{tabular*}{\textwidth}{@{\extracolsep\fill}lrlrlrl@{}}
\toprule
& \multicolumn{2}{c}{Block length 2} & \multicolumn{2}{c}{Block length 4} & \multicolumn{2}{c}{2000--2019} \\
\cmidrule(lr){2-3}\cmidrule(lr){4-5}\cmidrule(lr){6-7}
Dimension & $D$ & Verdict & $D$ & Verdict & $D$ & Verdict \\
\midrule
Output gap, HP(100) & 0.00 & n.d. & 0.00 & n.d. & 0.00 & n.d. \\
Output gap, HP(6.25) & 0.09 & n.d. & 0.09 & n.d. & 0.16 & Above \\
Output gap, Baxter--King & 0.17 & Above & 0.17 & Above & 0.29 & Above \\
Output gap, Christiano--Fitzgerald & 0.17 & Above & 0.17 & Above & 0.21 & Above \\
Output gap, Hamilton & 0.10 & n.d. & 0.10 & n.d. & 0.28 & Above \\
GDP per capita growth & 0.12 & n.d. & 0.12 & n.d. & 0.10 & n.d. \\
\midrule
Terms-of-trade changes & 0.26 & Above & 0.26 & Above & 0.13 & Above \\
CPI inflation & $-$0.03 & n.d. & $-$0.03 & n.d. & $-$0.02 & n.d. \\
Exchange-rate changes & $-$0.17 & n.d. & $-$0.17 & Below & $-$0.22 & n.d. \\
\botrule
\end{tabular*}
\tablenote{$D$ = Mongolia's coherence minus that of the median CCA member; verdicts from 90\% moving-block bootstrap intervals (1,999 replications): Above, Below, or n.d. = not distinguishable from zero. The baseline in Table~\ref{tab:coherence} of the main text uses blocks of three years and the full sample. The pre-pandemic window ends in 2019 for every series.}
\end{table}

\begin{table}[htbp]
\centering
\caption{Leave-one-member-out robustness of the coherence test}\label{S-tab:jackknife}%
\scriptsize
\begin{tabular*}{\textwidth}{@{\extracolsep\fill}lrlcc>{\raggedright\arraybackslash}p{4.6cm}@{}}
\toprule
Dimension & $D$ & Verdict & Range of $D$ & Same verdict & Members whose removal changes the verdict (new verdict) \\
\midrule
Output gap, HP(100) & 0.00 & n.d. & $-$0.06 to 0.02 & 8 of 8 & -- \\
Output gap, HP(6.25) & 0.09 & n.d. & 0.05 to 0.19 & 7 of 8 & Uzbekistan (Above) \\
Output gap, Baxter--King & 0.17 & Above & 0.13 to 0.21 & 7 of 8 & Turkmenistan (n.d.) \\
Output gap, Christiano--Fitzgerald & 0.17 & Above & 0.09 to 0.24 & 8 of 8 & -- \\
Output gap, Hamilton & 0.10 & n.d. & 0.06 to 0.14 & 8 of 8 & -- \\
GDP per capita growth & 0.12 & n.d. & 0.02 to 0.16 & 4 of 8 & Armenia (Above); Azerbaijan (Above); Georgia (Above); Kazakhstan (Above) \\
\midrule
Terms-of-trade changes & 0.26 & Above & 0.13 to 0.29 & 8 of 8 & -- \\
CPI inflation & $-$0.03 & n.d. & $-$0.08 to 0.04 & 8 of 8 & -- \\
Exchange-rate changes & $-$0.17 & Below & $-$0.26 to $-$0.12 & 4 of 8 & Armenia (n.d.); Georgia (n.d.); Kyrgyz Rep. (n.d.); Tajikistan (n.d.) \\
\botrule
\end{tabular*}
\tablenote{Each of the eight CCA economies is removed in turn from the reference group, and the coherence test of Table~\ref{tab:coherence} in the main text is repeated on the remaining seven members (moving-block bootstrap, block length 3, 1,999 replications). $D$ and Verdict refer to the full group. n.d. = not distinguishable from zero.}
\end{table}

\begin{table}[htbp]
\centering
\caption{Coherence of output gaps before and after removing common external factors, 2000--2025}\label{S-tab:residual}%
\scriptsize
\begin{tabular*}{\textwidth}{@{\extracolsep\fill}lrrrrrrc@{}}
\toprule
& \multicolumn{3}{c}{Mongolia} & \multicolumn{3}{c}{Median CCA member} & $D$, (c) \\
\cmidrule(lr){2-4}\cmidrule(lr){5-7}\cmidrule(lr){8-8}
Cycle measure & (a) Raw & (b) Global & (c) + Neighbors & (a) Raw & (b) Global & (c) + Neighbors & 90\% CI \\
\midrule
HP(100) & 0.36 & 0.20 & 0.12 & 0.37 & 0.27 & 0.18 & [$-$0.28, 0.11] \\
HP(6.25) & 0.46 & 0.28 & 0.18 & 0.37 & 0.12 & 0.07 & [0.02, 0.21] \\
Baxter--King & 0.53 & 0.38 & 0.34 & 0.36 & 0.17 & 0.15 & [0.09, 0.25] \\
Christiano--Fitzgerald & 0.57 & 0.48 & 0.42 & 0.41 & 0.29 & 0.26 & [0.15, 0.25] \\
Hamilton & 0.43 & 0.14 & 0.14 & 0.33 & 0.07 & 0.09 & [$-$0.20, 0.24] \\
Growth rate & 0.47 & 0.34 & 0.26 & 0.35 & 0.24 & 0.10 & [0.00, 0.21] \\
\botrule
\end{tabular*}
\tablenote{(a) Coherence of the output gaps as measured. (b) Coherence of the residuals from regressing each economy's output gap on the world output gap and the real commodity-price cycle (IMF all-commodity index deflated by US CPI), each filtered with the same method. (c) As (b), adding the output gaps of China and Russia. $D$ = Mongolia minus the median member; 90\% interval from the moving-block bootstrap described under Table~\ref{tab:coherence} in the main text. Within-CCA mean pairwise correlation under HP(100): 0.34 (a), 0.24 (b), 0.16 (c).}
\end{table}

\begin{table}[htbp]
\centering
\caption{Terms of trade, inflation and exchange rates}\label{S-tab:shocks}%
\footnotesize
\begin{tabular*}{\textwidth}{@{\extracolsep\fill}lrrrrrrr@{}}
\toprule
& \multicolumn{2}{c}{Terms of trade} & \multicolumn{3}{c}{CPI inflation} & \multicolumn{2}{c}{Exchange rate} \\
\cmidrule(lr){2-3}\cmidrule(lr){4-6}\cmidrule(lr){7-8}
Economy & Corr.\ MNG & S.d. & Mean & S.d. & Corr.\ MNG & Change & S.d. \\
\midrule
\textbf{Mongolia} & -- & 15.0 & 8.2 & 3.8 & -- & $-$60 & 5.9 \\
\midrule
Armenia & 0.30 & 5.7 & 3.5 & 3.0 & 0.58 & $-$5 & 6.6 \\
Azerbaijan & 0.61 & 25.5 & 5.8 & 4.3 & 0.41 & $-$53 & 10.8 \\
Georgia & 0.47 & 6.0 & 4.4 & 3.5 & 0.28 & $-$34 & 8.3 \\
Kazakhstan & 0.67 & 17.7 & 8.6 & 3.4 & 0.41 & $-$69 & 9.9 \\
Kyrgyz Rep. & 0.29 & 6.6 & 6.9 & 4.7 & 0.71 & $-$47 & 5.4 \\
Tajikistan & 0.63 & 8.3 & 6.3 & 2.4 & 0.54 & $-$59 & 7.8 \\
Turkmenistan & 0.50 & 37.4 & 6.7 & 4.8 & 0.31 & n.a. & n.a. \\
Uzbekistan & 0.60 & 8.9 & 11.5 & 2.5 & 0.03 & n.a. & 13.0 \\
\midrule
China & $-$0.44 & 5.6 & 2.0 & 1.3 & 0.46 & $-$6 & 3.7 \\
Russia & 0.54 & 17.9 & 7.2 & 3.4 & 0.47 & $-$67 & 12.5 \\
\botrule
\end{tabular*}
\tablenote{Terms of trade: correlation of annual percentage changes with Mongolia and standard deviation of annual changes, 2006--2024. Inflation: mean and standard deviation of annual CPI inflation, 2010--2025; correlation with Mongolia, 2005--2025. Exchange rate: cumulative change in US dollars per unit of local currency, 2010--2024 (negative = depreciation), and standard deviation of annual changes, 2011--2025. Uzbekistan's series starts in 2013 and Turkmenistan's ends in 2001. n.a. = not available.}
\end{table}

\begin{table}[htbp]
\centering
\caption{Governance (2025) and logistics performance (2023): Mongolia against the CCA}\label{S-tab:gov}%
\footnotesize
\begin{tabular*}{\textwidth}{@{\extracolsep\fill}lrrrrc@{}}
\toprule
 & Mongolia & Mongolia, 2010 & Kazakhstan & CCA median & Mongolia's rank \\
\midrule
\multicolumn{6}{@{}l}{\textit{Worldwide Governance Indicators (estimate, about $-$2.5 to 2.5), 2025}}\\
Voice and accountability & 0.24 & 0.28 & $-$0.96 & $-$1.11 & 1 of 9 \\
Political stability & 0.57 & 0.67 & $-$0.20 & $-$0.15 & 1 of 9 \\
Government effectiveness & $-$0.21 & $-$0.38 & 0.10 & $-$0.22 & 5 of 9 \\
Regulatory quality & $-$0.05 & $-$0.27 & 0.02 & $-$0.19 & 5 of 9 \\
Rule of law & $-$0.12 & $-$0.29 & $-$0.41 & $-$0.55 & 2 of 9 \\
Control of corruption & $-$0.45 & $-$0.62 & $-$0.26 & $-$0.74 & 4 of 9 \\
\midrule
\multicolumn{6}{@{}l}{\textit{Logistics Performance Index (score 1--5), 2023 edition}}\\
Overall & 2.5 &  & 2.7 & 2.55 & 4 of 7 \\
Customs & 2.5 &  & 2.6 & 2.55 & 4 of 7 \\
Infrastructure & 2.3 &  & 2.5 & 2.45 & 6 of 7 \\
International shipments & 2.5 &  & 2.6 & 2.55 & 4 of 7 \\
Logistics competence & 2.3 &  & 2.7 & 2.60 & 6 of 7 \\
Tracking and tracing & 2.4 &  & 2.8 & 2.35 & 3 of 7 \\
Timeliness & 2.7 &  & 2.9 & 2.85 & 5 of 7 \\
\botrule
\end{tabular*}
\tablenote{Sources: World Bank Worldwide Governance Indicators \citep{Kaufmann2011} and Logistics Performance Index \citep{Arvis2023}. Ranks among Mongolia and the CCA economies with data (1 = best); the logistics index covers Armenia, Georgia, Kazakhstan, Kyrgyz Rep., Tajikistan, Uzbekistan.}
\end{table}

\begin{table}[htbp]
\centering
\caption{Global Competitiveness Index pillars, 2017--18 edition: Mongolia against Kazakhstan and the CCA average (score 1--7)}\label{S-tab:gci}%
\footnotesize
\begin{tabular*}{\textwidth}{@{\extracolsep\fill}lrrrrrr@{}}
\toprule
Pillar & MNG & KAZ & CCA avg. & MNG$-$CCA & MNG$-$KAZ & MNG rank \\
\midrule
Institutions & 3.37 & 4.03 & 4.13 & $-$0.76 & $-$0.66 & 7 of 7 \\
Infrastructure & 3.11 & 4.20 & 3.86 & $-$0.75 & $-$1.09 & 6 of 7 \\
Financial market development & 3.00 & 3.30 & 3.72 & $-$0.72 & $-$0.30 & 7 of 7 \\
Goods market efficiency & 3.95 & 4.29 & 4.47 & $-$0.52 & $-$0.34 & 7 of 7 \\
Business sophistication & 3.30 & 3.56 & 3.80 & $-$0.50 & $-$0.26 & 6 of 7 \\
Market size & 3.00 & 4.55 & 3.33 & $-$0.33 & $-$1.55 & 4 of 7 \\
Innovation & 2.99 & 3.22 & 3.26 & $-$0.27 & $-$0.23 & 5 of 7 \\
Health and primary education & 5.59 & 5.95 & 5.82 & $-$0.23 & $-$0.36 & 7 of 7 \\
Labor market efficiency & 4.23 & 4.57 & 4.44 & $-$0.21 & $-$0.34 & 6 of 7 \\
Macroeconomic environment & 4.37 & 4.17 & 4.45 & $-$0.08 & 0.20 & 4 of 7 \\
Higher education and training & 4.51 & 4.57 & 4.30 & 0.21 & $-$0.06 & 2 of 7 \\
Technological readiness & 4.18 & 4.63 & 3.95 & 0.23 & $-$0.45 & 4 of 7 \\
\botrule
\end{tabular*}
\tablenote{World Economic Forum, Global Competitiveness Report 2017 edition. CCA average covers the 6 CCA economies with data (Armenia, Azerbaijan, Georgia, Kazakhstan, Kyrgyz Rep., Tajikistan). Rows sorted by Mongolia's gap to the CCA average. Rank among Mongolia and those economies. The index was discontinued in this form after the 2017--18 edition and rests partly on an executive opinion survey.}
\end{table}

\begin{table}[htbp]
\centering
\caption{Robustness of the Mongolia--CCA gravity coefficients}\label{S-tab:ppmlrobust}%
\scriptsize
\begin{tabular*}{\textwidth}{@{\extracolsep\fill}>{\raggedright\arraybackslash}p{5.4cm}rrrrrrr@{}}
\toprule
& \multicolumn{3}{c}{Both directions} & \multicolumn{3}{c}{Mongolian exports} & \\
\cmidrule(lr){2-4}\cmidrule(lr){5-7}
Sample, controls or estimator & $\gamma$ & S.e. & Norm/actual & $\gamma_X$ & S.e. & Norm/actual & Obs. \\
\midrule
Baseline, columns (2) and (3) & $-$0.08 & (0.55) & 1.08 & $-$1.72$^{***}$ & (0.50) & 5.6 & 35,245 \\
Years 2017--2021 (before the 2022 sanctions) & 0.10 & (0.64) & 0.91 & $-$1.83$^{**}$ & (0.72) & 6.2 & 22,482 \\
Years 2022--2024 & $-$0.31 & (0.50) & 1.37 & $-$1.83$^{***}$ & (0.46) & 6.2 & 12,763 \\
Importer-reported flows only & $-$0.23 & (0.55) & 1.26 & $-$1.60$^{***}$ & (0.51) & 4.9 & 29,468 \\
Adding a both-landlocked control & $-$0.87 & (0.57) & 2.39 & $-$2.50$^{***}$ & (0.52) & 12.2 & 35,245 \\
Without the CIS, EAEU and agreement variables & $-$0.26 & (0.54) & 1.29 & $-$1.90$^{***}$ & (0.49) & 6.7 & 35,245 \\
Excluding all trade with China and Russia & $-$1.31$^{***}$ & (0.39) & 3.70 & $-$2.04$^{***}$ & (0.72) & 7.7 & 26,121 \\
Positive flows only & $-$0.06 & (0.55) & 1.06 & $-$1.66$^{***}$ & (0.49) & 5.2 & 24,454 \\
OLS on log positive flows & 0.95 & (0.62) & 0.39 & 0.09 & (0.90) & 0.9 & 24,454 \\
\botrule
\end{tabular*}
\tablenote{Pooled coefficients use the specification of column (2) of Table~\ref{tab:ppml} in the main text and export coefficients that of column (3); when trade with China and Russia is excluded, the Mongolia--China and Mongolia--Russia dummies are dropped. All PPML rows include exporter-year and importer-year fixed effects, with standard errors clustered by pair. Norm/actual = $e^{-\gamma}$. Observations refer to the pooled specification. $^{*}$ $p<0.1$, $^{**}$ $p<0.05$, $^{***}$ $p<0.01$.}
\end{table}

\begin{table}[htbp]
\centering
\caption{Mongolia's trade with the CCA economies against the gravity norm, average 2022--2024 (US\$ million)}\label{S-tab:potential}%
\footnotesize
\begin{tabular}{@{}lrrrr@{}}
\toprule
& \multicolumn{2}{c}{Mongolian exports} & \multicolumn{2}{c}{Mongolian imports} \\
\cmidrule(lr){2-3}\cmidrule(lr){4-5}
Partner & Actual & Norm & Actual & Norm \\
\midrule
Kazakhstan & 6.5 & 24.0 & 68.5 & 26.2 \\
Uzbekistan & 4.0 & 15.8 & 8.6 & 5.4 \\
Azerbaijan & 0.8 & 5.5 & 0.4 & 5.1 \\
Kyrgyz Rep. & 1.2 & 5.0 & 4.3 & 1.4 \\
Georgia & 0.0 & 4.8 & 3.2 & 0.8 \\
Armenia & 0.0 & 2.9 & 0.6 & 1.2 \\
Turkmenistan & 0.0 & 1.4 & 0.0 & 2.2 \\
Tajikistan & 0.0 & 1.3 & 0.1 & 0.3 \\
\midrule
\textbf{Total} & 12.6 & 60.6 & 85.7 & 42.7 \\
\quad Norm/actual (90\% interval) &  & 5.6 (2.5--12.7) &  & 0.5 (0.2--1.5) \\
\botrule
\end{tabular}
\tablenote{Norm = trade predicted by column (3) of Table~\ref{tab:ppml} in the main text with the Mongolia--CCA coefficients set to zero. Norm/actual = $e^{-\gamma}$ for each direction; the interval uses the 90\% confidence bounds of $\gamma$.}
\end{table}

\begin{table}[htbp]
\centering
\caption{Ex ante simulation of an agreement effect on Mongolia--CCA trade (US\$ million a year)}\label{S-tab:simulation}%
\scriptsize
\begin{tabular*}{\textwidth}{@{\extracolsep\fill}>{\raggedright\arraybackslash}p{4.2cm}rrrrrr@{}}
\toprule
& & \multicolumn{3}{c}{Mongolian exports} & \multicolumn{2}{c}{Mongolian imports} \\
\cmidrule(lr){3-5}\cmidrule(lr){6-7}
Scenario & Coef. & Base & Change [90\% CI] & \% of gap [90\% CI] & Base & Change [90\% CI] \\
\midrule
A. EAEU-equivalent effect on trade with Armenia, Kazakhstan and the Kyrgyz Republic & 0.75$^{*}$ & 7.8 & 8.6 [0.5, 24.9] & 18 [1, 52] & 73.5 & 81.3 [4.4, 234.3] \\
B. EAEU-equivalent effect on trade with all eight CCA economies & 0.75$^{*}$ & 12.6 & 13.9 [0.7, 40.2] & 29 [2, 84] & 85.7 & 94.9 [5.1, 273.3] \\
C. Effect of the average other trade agreement, as in A & $-$0.26 & 7.8 & $-$1.8 [$-$4.1, 2.0] & $-$4 [$-$9, 4] & 73.5 & $-$16.8 [$-$38.8, 19.1] \\
\midrule
\multicolumn{7}{@{}l}{\textit{Sensitivity of A: EAEU coefficient from each PPML variant of Table~\ref{S-tab:ppmlrobust}}} \\
\quad Baseline, columns (2) and (3) & 0.75 & 7.8 & 8.6 & 18 &  &  \\
\quad Years 2017--2021 (before the 2022 sanctions) & 0.82 & 7.8 & 9.9 & 21 &  &  \\
\quad Years 2022--2024 & 0.51 & 7.8 & 5.2 & 11 &  &  \\
\quad Importer-reported flows only & 0.80 & 7.8 & 9.5 & 20 &  &  \\
\quad Adding a both-landlocked control & 0.82 & 7.8 & 9.9 & 21 &  &  \\
\quad Excluding all trade with China and Russia & 0.12 & 7.8 & 1.0 & 2 &  &  \\
\quad Positive flows only & 0.73 & 7.8 & 8.4 & 18 &  &  \\
\botrule
\end{tabular*}
\tablenote{Partial-equilibrium effect holding multilateral resistance constant: each covered flow rises by $e^{b}-1$, where $b$ is the coefficient on both partners being EAEU members (A, B) or on another trade agreement (C) in column (3) of Table~\ref{tab:ppml} in the main text. Base = actual flows covered by the scenario, average 2022--2024. Gap = gravity norm minus actual exports to all eight CCA economies (US\$48.0 million). Because the 2026 interim agreement covers only 367 tariff lines, scenarios A and B are upper bounds. Sensitivity rows repeat scenario A with the EAEU coefficient from each variant, holding base flows and the gap at their baseline values; the OLS variant is omitted.}
\end{table}

\begin{table}[htbp]
\centering
\caption{Cross-pair tests of the Proposition: co-movement, trade and complementarity across the nine economies}\label{S-tab:crosspair}%
\scriptsize
\begin{tabular*}{\textwidth}{@{\extracolsep\fill}lrrrr@{}}
\toprule
& \multicolumn{2}{c}{Raw co-movement} & \multicolumn{2}{c}{Residual co-movement} \\
\cmidrule(lr){2-3}\cmidrule(lr){4-5}
Test & Rank corr. & QAP $p$ & Rank corr. & QAP $p$ \\
\midrule
\multicolumn{5}{@{}l}{\textit{A. Output-gap co-movement against bilateral trade intensity (36 pairs)}} \\
\quad HP(100) & 0.03 & 0.869 & 0.19 & 0.318 \\
\quad HP(6.25) & 0.09 & 0.638 & 0.13 & 0.372 \\
\quad Baxter--King & $-$0.11 & 0.649 & $-$0.14 & 0.463 \\
\quad Christiano--Fitzgerald & $-$0.14 & 0.592 & $-$0.04 & 0.842 \\
\quad Hamilton & $-$0.08 & 0.764 & $-$0.08 & 0.707 \\
\quad Growth rate & $-$0.10 & 0.618 & $-$0.08 & 0.656 \\
\midrule
\multicolumn{5}{@{}l}{\textit{B. Trade complementarity against commodity dependence}} \\
\quad Joint dependence, all 36 pairs & $-$0.81 & 0.003 &  &  \\
\quad Joint dependence, 28 pairs without Mongolia & $-$0.81 & 0.008 &  &  \\
\quad Exporter's commodity share (72 ordered pairs) & $-$0.85 & $<$0.001 &  &  \\
\quad Importer's commodity share (72 ordered pairs) & 0.03 & 0.749 &  &  \\
\midrule
\multicolumn{5}{@{}l}{\textit{C. Fall in coherence when common factors are removed against commodity dependence (9 economies)}} \\
\quad Rank correlation & 0.42 & 0.271 &  &  \\
\multicolumn{5}{@{}p{14cm}@{}}{\quad Fall by economy (commodity share, \%): Turkmenistan 0.25 (94); Azerbaijan 0.26 (93); Mongolia 0.23 (93); Kazakhstan 0.29 (80); Tajikistan 0.18 (70); Armenia 0.29 (61); Uzbekistan 0.17 (53); Kyrgyz Rep. 0.14 (51); Georgia 0.24 (23)} \\
\botrule
\end{tabular*}
\tablenote{Spearman rank correlations; in panels B and C the first two columns give the correlation and its $p$-value. Pairs that share an economy are not independent, so $p$-values come from 9,999 permutations of the economy labels (quadratic assignment procedure; \citealp{Krackhardt1988}); in panel C the commodity shares are permuted. Co-movement: correlation of output gaps, 2000--2025, as measured (raw) and after removing the world output gap, real commodity prices and the cycles of China and Russia (residual; Equation~\ref{eq:resid} in the main text). Trade intensity: $T_{ij}=(X_{ij}+X_{ji})/(X_i+M_i+X_j+M_j)$, logged, summed over 2017--2024; the median pair trades 0.08\% of the two economies' total trade with each other. Complementarity: mean of the trade complementarity indices in both directions (Table~\ref{S-tab:tcimatrix}). Commodity dependence: share of minerals, fuels and metals (HS chapters 25--27 and 68--81) in exports, 2022--2024; joint dependence is the geometric mean of the two shares. Panel B, last two rows: complementarity of each exporter's exports with each importer's imports, against the exporter's and the importer's commodity share. Panel C: mean correlation with the other eight economies, averaged over the six cycle measures, raw minus residual.}
\end{table}

\begin{table}[htbp]
\centering
\caption{Product structure of trade: Mongolia against the CCA members, 2022--2024}\label{S-tab:compl}%
\footnotesize
\begin{tabular}{@{}>{\raggedright\arraybackslash}p{6.4cm}rrcc@{}}
\toprule
Index & Mongolia & Median member & Member range & Mongolia's rank \\
\midrule
Export complementarity: own exports with members' imports & 14.7 & 30.8 & 11.8--46.3 & 8 of 9 \\
Import complementarity: members' exports with own imports & 31.3 & 28.7 & 24.6--33.6 & 3 of 9 \\
Export similarity with members & 38.8 & 31.1 & 23.7--36.8 & 1 of 9 \\
Export concentration (Herfindahl index) & 0.41 & 0.19 & 0.09--0.87 & 7 of 9 \\
Share of three largest HS chapters in exports (\%) & 90.9 & 62.6 & 39.5--97.7 & 7 of 9 \\
\botrule
\end{tabular}
\tablenote{UN Comtrade trade with the world by HS 2-digit chapter \citep{Comtrade2026}, product shares averaged over the years available. Complementarity \citep{Michaely1996} and similarity \citep{FingerKreinin1979} as in Equation~\ref{eq:tci} of the main text, 0--100; each economy's value is its mean over the CCA members other than itself. Rank 1 = highest complementarity or similarity, or lowest concentration. Memo: Mongolia's export complementarity with China's imports is 37.7.}
\end{table}

\begin{table}[htbp]
\centering
\caption{Bilateral trade complementarity indices, 2022--2024}\label{S-tab:tcimatrix}%
\scriptsize
\begin{tabular*}{\textwidth}{@{\extracolsep\fill}lrrrrrrrrr@{}}
\toprule
Exporter $\downarrow$ / importer $\rightarrow$ & MNG & ARM & AZE & GEO & KAZ & KGZ & TJK & TKM & UZB \\
\midrule
\textbf{MNG} & -- & 20 & 19 & 18 & 12 & 14 & 16 & 6 & 13 \\
ARM & 31 & -- & 40 & 37 & 40 & 31 & 28 & 35 & 33 \\
AZE & 29 & 17 & -- & 17 & 12 & 17 & 19 & 9 & 15 \\
GEO & 45 & 39 & 43 & -- & 46 & 48 & 45 & 35 & 43 \\
KAZ & 38 & 26 & 29 & 30 & -- & 26 & 35 & 20 & 31 \\
KGZ & 39 & 66 & 49 & 48 & 48 & -- & 39 & 35 & 39 \\
TJK & 17 & 22 & 21 & 23 & 21 & 19 & -- & 14 & 19 \\
TKM & 26 & 12 & 12 & 13 & 7 & 12 & 16 & -- & 11 \\
UZB & 27 & 53 & 36 & 31 & 30 & 33 & 28 & 25 & -- \\
\botrule
\end{tabular*}
\tablenote{Each cell gives the complementarity of the row economy's exports with the column economy's imports (0--100) \citep{Michaely1996}, from HS 2-digit trade with the world. The main text shows the same matrix as a heat map (Figure~\ref{fig:tciheat}); see also the note to Table~\ref{S-tab:compl}.}
\end{table}

\begin{table}[htbp]
\centering
\caption{Product-level upper bound on Mongolia's exports to the CCA, average 2022--2024 (US\$ million a year)}\label{S-tab:bound}%
\scriptsize
\begin{tabular}{@{}>{\raggedright\arraybackslash}p{6.2cm}rrr@{}}
\toprule
Product group & Mongolia's exports to world & CCA imports from world & Upper bound \\
\midrule
Minerals, fuels and metals & 12,898 & 33,606 & 11,226 \\
Agri-food and animal products & 786 & 19,573 & 390 \\
Manufactures and textiles & 187 & 96,667 & 187 \\
\textbf{Total} & 13,871 & 149,847 & 11,802 \\
\midrule
\multicolumn{4}{@{}l}{\textit{Largest bounds outside minerals, fuels and metals (HS chapter)}}\\
\quad 02 Meat & 103.4 & 1,142 & 103.4 \\
\quad 08 Fruit and nuts & 98.8 & 1,261 & 98.8 \\
\quad 16 Meat and fish preparations & 78.3 & 397 & 78.3 \\
\quad 88 Aircraft and parts & 48.3 & 1,929 & 48.3 \\
\quad 61 Knitted apparel & 42.8 & 2,014 & 42.8 \\
\quad 84 Machinery & 36.7 & 20,221 & 36.7 \\
\quad 51 Wool and fine animal hair & 427.8 & 31 & 30.9 \\
\quad 12 Oil seeds & 29.9 & 515 & 29.9 \\
\quad 05 Other animal products & 18.1 & 41 & 18.1 \\
\quad 87 Vehicles & 16.9 & 17,754 & 16.9 \\
\botrule
\end{tabular}
\tablenote{Upper bound for each HS 2-digit chapter = the smaller of Mongolia's exports to the world and the eight CCA economies' combined imports from the world \citep{Comtrade2026}; group values sum the chapters. Agri-food and animal products = HS 01--24, 41, 43 and 51; minerals, fuels and metals = HS 25--27 and 68--81; manufactures and textiles = all other chapters. Because chapters group distinct products (coal and refined petroleum in HS 27, for example), the bound overstates what Mongolia could sell, most of all for minerals.}
\end{table}

\begin{table}[htbp]
\centering
\caption{Calibrated gravity benchmark for Mongolia's trade with CCA economies (US\$ million)}\label{S-tab:gravity}%
\footnotesize
\begin{tabular*}{\textwidth}{@{\extracolsep\fill}lrrrrrr@{}}
\toprule
& & & \multicolumn{2}{c}{China-calibrated} & \multicolumn{2}{c}{Russia-calibrated} \\
\cmidrule(lr){4-5}\cmidrule(lr){6-7}
Partner & Dist. (km) & GDP (\$bn) & $\theta=1$ & $\theta\in[0.8,1.2]$ & $\theta=1$ & $\theta\in[0.8,1.2]$ \\
\midrule
Kazakhstan & 2,559 & 291 & 134 & 115--157 & 702 & 623--790 \\
Uzbekistan & 3,040 & 121 & 47 & 39--57 & 246 & 226--268 \\
Kyrgyz Rep. & 2,566 & 18 & 8 & 7--10 & 44 & 39--49 \\
Tajikistan & 3,221 & 14 & 5 & 4--6 & 28 & 26--30 \\
Turkmenistan & 4,035 & 69 & 20 & 16--26 & 105 & 102--108 \\
Azerbaijan & 4,520 & 74 & 19 & 15--25 & 101 & 101--102 \\
Armenia & 4,923 & 26 & 6 & 5--8 & 33 & 32--33 \\
Georgia & 4,815 & 34 & 8 & 6--11 & 44 & 43--44 \\
\midrule
\textbf{Total CCA} &  &  & 249 & 206--300 & 1,302 & 1,194--1,422 \\
\botrule
\end{tabular*}
\tablenote{Expected trade $\hat T_j = k\,Y_j/D_j^{\theta}$, with $k$ calibrated on Mongolia's 2024 trade with China or Russia \citep{WTO2025}; $Y_j$ = 2024 nominal GDP \citep{IMFWEO2026}; $D_j$ = great-circle distance between capitals. Because both reference partners border Mongolia, the calibration embeds a contiguity premium and overstates expected trade with non-contiguous partners.}
\end{table}

\begin{table}[htbp]
\centering
\caption{Trade agreements coded for the gravity model}\label{S-tab:rta}%
\scriptsize
\begin{tabular}{@{}>{\raggedright\arraybackslash}p{4.6cm}>{\raggedright\arraybackslash}p{3.6cm}>{\raggedright\arraybackslash}p{3.6cm}r@{}}
\toprule
Agreement & Parties & Partners & In force \\
\midrule
Eurasian Economic Union (customs union) & RUS, BLR, KAZ, ARM, KGZ & (among members) & 2015 \\
EAEU-Viet Nam FTA & RUS, BLR, KAZ, ARM, KGZ & VNM & 2016 \\
EAEU-Iran interim agreement & RUS, BLR, KAZ, ARM, KGZ & IRN & 2019 \\
EAEU-Serbia FTA & RUS, BLR, KAZ, ARM, KGZ & SRB & 2021 \\
Russia-Serbia FTA & RUS & SRB & 2006 \\
Georgia-EU DCFTA & GEO & EU member states & 2014 \\
Georgia-EU DCFTA / Georgia-UK agreement & GEO & GBR & 2014 \\
Georgia-EFTA FTA & GEO & CHE, NOR, ISL, LIE & 2017 \\
Georgia-Turkey FTA & GEO & TUR & 2008 \\
Georgia-China FTA & GEO & CHN & 2018 \\
Georgia-Hong Kong FTA & GEO & HKG & 2019 \\
Mongolia-Japan EPA & MNG & JPN & 2016 \\
Asia-Pacific Trade Agreement & CHN, IND, KOR, BGD, LKA, LAO & (among members) & 2002 \\
Asia-Pacific Trade Agreement (Mongolia accession) & MNG & CHN, IND, KOR, BGD, LKA, LAO & 2021 \\
ASEAN-China FTA & CHN & BRN, KHM, IDN, LAO, MYS, MMR, PHL, SGP, THA, VNM & 2005 \\
China-Hong Kong CEPA & CHN & HKG & 2004 \\
China-Macao CEPA & CHN & MAC & 2004 \\
China-Chile FTA & CHN & CHL & 2006 \\
China-Pakistan FTA & CHN & PAK & 2007 \\
China-New Zealand FTA & CHN & NZL & 2008 \\
China-Peru FTA & CHN & PER & 2010 \\
China-Costa Rica FTA & CHN & CRI & 2011 \\
China-Iceland FTA & CHN & ISL & 2014 \\
China-Switzerland FTA & CHN & CHE & 2014 \\
China-Korea FTA & CHN & KOR & 2015 \\
China-Australia FTA & CHN & AUS & 2015 \\
China-Mauritius FTA & CHN & MUS & 2021 \\
Regional Comprehensive Economic Partnership & CHN, JPN, KOR, AUS, NZL, BRN, KHM, IDN, LAO, MYS, MMR, PHL, SGP, THA, VNM & (among members) & 2022 \\
China-Serbia FTA & CHN & SRB & 2024 \\
China-Nicaragua FTA & CHN & NIC & 2024 \\
China-Ecuador FTA & CHN & ECU & 2024 \\
\botrule
\end{tabular}
\tablenote{Agreements in force during 2017--2024 that involve at least one of the eleven focal economies, other than the Commonwealth of Independent States free trade network, which is captured by the CIS-area dummy. The EAEU customs union enters as a separate dummy. Entry years are the year of entry into force.}
\end{table}

\begin{table}[htbp]
\centering
\caption{Integration options for Mongolia and the CCA}\label{S-tab:options}%
\footnotesize
\begin{tabular}{@{}>{\raggedright\arraybackslash}p{3.1cm}>{\raggedright\arraybackslash}p{4.3cm}>{\raggedright\arraybackslash}p{3.6cm}>{\raggedright\arraybackslash}p{1.8cm}@{}}
\toprule
Option & Requirement & Value for Mongolia & Feasibility by 2030 \\
\midrule
Trade facilitation and corridors & Single windows, transit agreements, CAREC projects & Highest: lowers costs with all partners & High \\
Full FTA with the EAEU; agreement with Uzbekistan & Use the review clause of the 2026 interim agreement & Moderate: food, fuel, livestock trade & Medium \\
Services, investment and payment links & Recognition of standards, local-currency settlement, investment treaties & Moderate & Medium \\
Customs union (EAEU membership) & Adopt the EAEU common external tariff & Uncertain; trade-diversion risk & Low \\
Common market & Free movement of labor and capital, supranational rules & Low at current trade levels & Very low \\
Monetary union & Common currency, central bank, fiscal backstop & Negative: loses the shock absorber & Not advisable \\
\botrule
\end{tabular}
\end{table}

\clearpage
\section*{S2. Supplementary Figures}

\begin{figure}[htbp]
\centering
\includegraphics[width=0.95\textwidth]{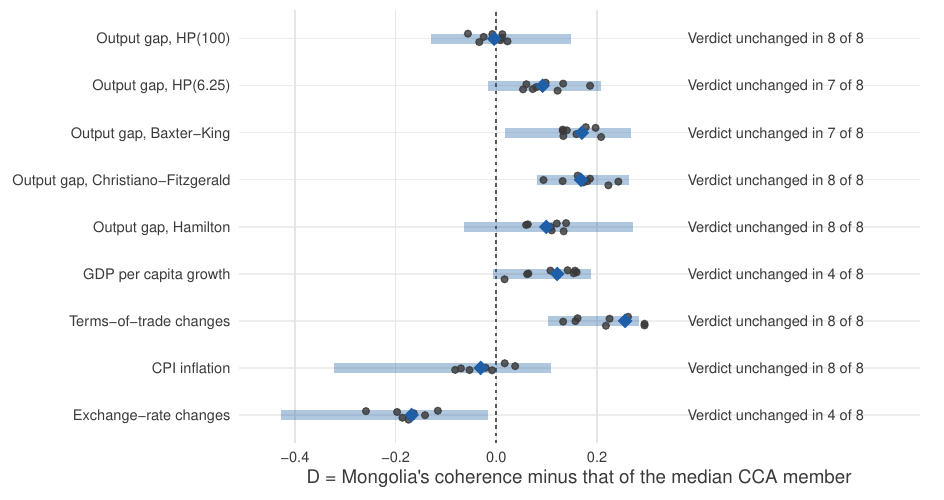}
\caption{Leave-one-member-out robustness of the coherence test: difference between Mongolia's mean correlation with the other members and the median member's (Equation~\ref{eq:coherence} of the main text), with each CCA economy dropped in turn. The shaded band is the 90\% bootstrap interval with all eight members. Source: authors' calculations.}\label{S-fig:jackknife}
\end{figure}

\begin{figure}[htbp]
\centering
\includegraphics[width=0.88\textwidth]{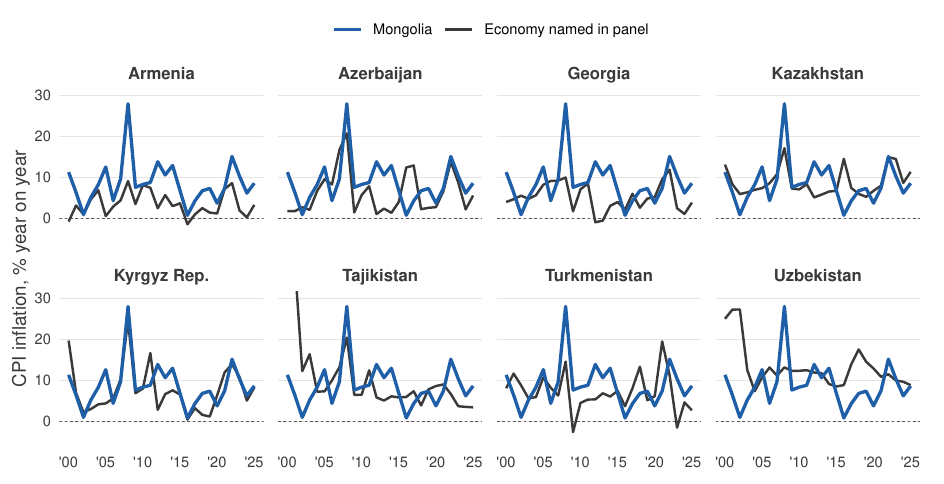}
\caption{CPI inflation (\% year on year), 2000--2025: each CCA economy against Mongolia. Mongolian inflation follows the regional swings but peaked higher in 2008 than anywhere in the CCA. Vertical axis truncated at 30\%. Source: IMF World Economic Outlook.}\label{S-fig:inflts}
\end{figure}

\begin{figure}[htbp]
\centering
\includegraphics[width=0.88\textwidth]{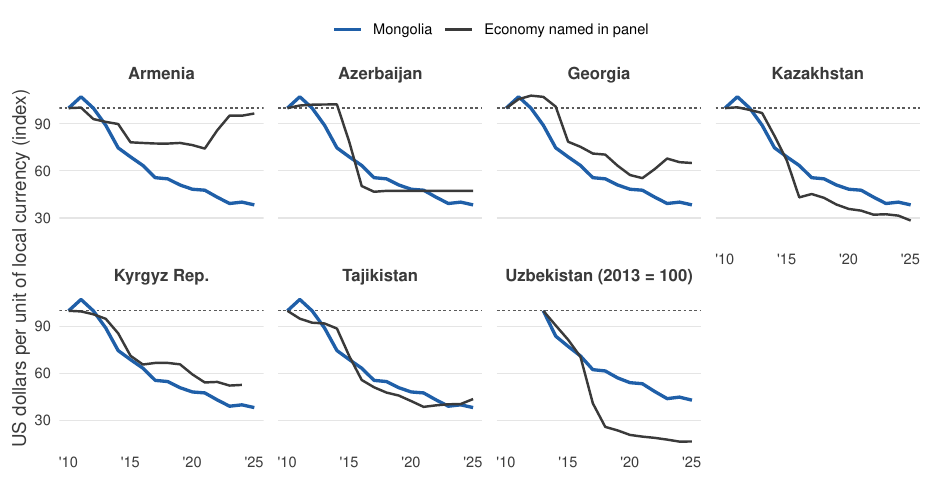}
\caption{Exchange rates (US dollars per unit of local currency, 2010 = 100; Uzbekistan 2013 = 100), 2010--2025: each CCA economy against Mongolia. A fall is a depreciation. The togrog's steady slide contrasts with the step devaluations of the manat in 2015 and the sum in 2017. Turkmenistan's series ends in 2001. Source: IMF exchange rate statistics.}\label{S-fig:er}
\end{figure}

\begin{figure}[htbp]
\centering
\includegraphics[width=0.72\textwidth]{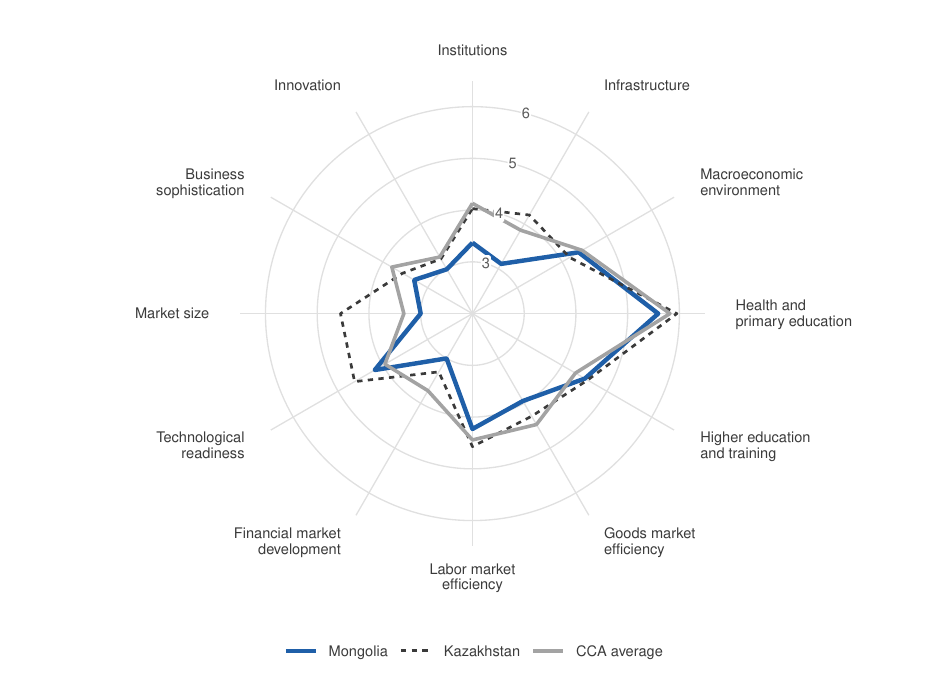}
\caption{Global Competitiveness Index pillars (score 1--7), 2017--18 edition, the last comparable edition: Mongolia, Kazakhstan and the average of the six CCA economies with data. Source: World Economic Forum.}\label{S-fig:gciradar}
\end{figure}

\clearpage
\end{singlespace}

\end{document}